\documentclass[aps,prx,reprint,floatfix,superscriptaddress,amsmath,amssymb]{revtex4-2}

\usepackage{graphicx}
\usepackage{amsfonts}
\usepackage{xcolor}
\usepackage[colorlinks=true,linkcolor=blue,citecolor=blue,urlcolor=blue]{hyperref}

\newcommand{\etal}{\emph{et al. }}

\begin{document}

\title{Bounded-confidence opinion dynamics on graphons}

\author{Alina Dubovskaya}
\email{alina.dubovskaya@ul.ie}
\affiliation{Centre for Social Issues Research, Department of Psychology, University of Limerick, Limerick, V94 T9PX, Ireland}
\affiliation{Mathematics Applications Consortium for Science and Industry (MACSI), Department of Mathematics and Statistics, University of Limerick, Limerick, V94 T9PX, Ireland}
\affiliation{Lero, the Research Ireland Centre for Software, University of Limerick, Limerick, V94 T9PX, Ireland}

\author{Mason A. Porter}
\email{mason.porter@su.se}
\affiliation{Nordita (Nordic Institute for Theoretical Physics), Stockholm University, KTH Royal Institute of Technology, and Uppsala University, Hannes Alfv\'ens v\"ag 12, 106 91 Stockholm, Sweden}
\affiliation{Department of Mathematics, Stockholm University, 106 91 Stockholm, Sweden}
\affiliation{Santa Fe Institute, Santa Fe, NM 87501, USA}
\affiliation{Digital Futures, 100 44 Stockholm, Sweden}

\date{\today}


\begin{abstract}
In bounded-confidence models (BCMs) of opinion dynamics, agents on a network have continuous-valued opinions. When two agents interact with each other, they adjust their opinions if and only 
if their opinions are sufficiently similar. In investigations of BCMs, a key object of study is the properties of the opinion clusters that emerge due to repeated local interactions.
 Mean-field (MF) descriptions of BCMs yield analytically tractable approximations, but researchers have derived MF approximations of BCMs only for a few special families of networks. 
 It is much more common to study the dynamics of BCMs using agent-based simulations. In this paper, we develop an approach to study the Deffuant--Weisbuch (DW) BCM on
 a broad class of networks through an MF approximation on \emph{graphons}, which are limiting objects of graph sequences 
 (for a broad class of graphs, which traditionally are dense but need not be) and yield closed-form limiting descriptions of many popular network families.
 We derive an MF DW equation for an arbitrary graphon and use it to show that DW dynamics on any \emph{degree-homogeneous} graphon, which 
 includes both Erd\H{o}s--R\'enyi (ER) graphons and Watts--Strogatz (WS) graphons as special cases, coincides with the DW dynamics for a fully-mixed population. 
 Our analysis thereby explains the qualitatively similar behavior that has 
 been reported for the DW model on many networks that appear to differ structurally from each other.
 
 \medskip
 
 We show that DW dynamics on large graphs are governed by the \emph{degree function} 
 of a graphon, and the DW model in the large-network limit thus evolves identically on
  dense and sparse graphs that have the same normalized degree distributions.
  The MF DW model on a graphon thereby simultaneously describes an entire family
  of networks, and one can thus replace
  DW simulations on dense graphs by somewhat less costly
  simulations of the DW model on sparse graphs, which one can obtain either by sampling from the same graphon or by independently filtering the edges of a
  dense graph (i.e., by keeping each edge independently with a fixed probability).
On heterogeneous networks, such as stochastic-block-model (SBM) graphs and graphs that one samples from a particular 
power-law graphon, the network topology accelerates convergence and ``freezes" the opinions of small-degree nodes with extreme opinions, 
with those nodes no longer updating their opinions while opinions are still changing elsewhere in a network.
These frozen nodes are akin to the unsynchronized mass of oscillators in chimera states of models of coupled oscillators. Using this insight, 
we refine the notion of an ``opinion cluster" by defining such a cluster as a connected component of at least two nodes in an effective-interaction network, which is a
time-dependent network of nodes that are able to change their opinions when they interact with each other. By comparing our solutions of our MF DW model with the result of 
agent-based simulations, we illustrate the dependence of the agent-based DW dynamics on network size and demonstrate that it converges to the 
MF DW solution as a network becomes infinitely large. We also separate such finite-size effects from ensemble-averaging artifacts, which causes the mean density 
across simulations on small graphs to be unrepresentative of any single simulation. Taken together, our results illustrate that using an
MF DW description with graphons is a useful framework for the systematic study of bounded-confidence opinion dynamics on a wide variety of network topologies. More generally, we expect that using graphon descriptions will lead to numerous insightful results in the study of many dynamical processes on networks.
\end{abstract}

\maketitle



\section{Introduction}

How collective opinions emerge, coalesce, and fragment from repeated local interactions between individuals is a key question in the social, information, and physical sciences~\cite{Flache2017,Noorazar2020,noorazar2020classical,starnini2026opinion,Caldarelli2026,manifesto2026,Castellano2009,jusup2022}. Starting in the middle 
of the 20th century, many researchers developed a wide variety of models of opinion dynamics to study these processes 
quantitatively~\cite{french1956formal,degroot1974reaching,clifford1973model,holley1975ergodic,friedkin1990social}. A notable tool in such efforts is statistical physics, and researchers 
have gained a wealth of insights by treating individuals as interacting agents with opinions evolve that according to simple update rules and then analyze the macroscale patterns 
that arise from those microscale interactions~\cite{galam1982sociophysics,Castellano2009,dubovskaya_plos,starnini2026opinion}.

 Bounded-confidence models (BCMs) are a family of agent-based models (ABMs) of opinion dynamics in which an agents have continuous-valued opinions and adjust their opinions 
 when they interact with an agent whose opinion is sufficiently close to theirs~\cite{Deffuant2000,Weisbuch2002,Hegselmann2002,bernardo2024}.
 This interaction rule, which simplistically encodes the idea of ``selective exposure" from social psychology~\cite{selective_exposure_def}, encourages homophily~\cite{homophily1}, 
 which is the tendency of individuals to form ties with individuals that are similar to them.
 Although traditional BCMs have a simple rule for the local updates of agent opinions, with one key parameter (a ``confidence bound", which governs what it means for opinions to be sufficiently similar) 
 and commonly an auxiliary parameter (which governs how much agents compromise in a single opinion update), they produce rich behavior.
 As the confidence bound decreases, the steady-state opinions of a population
  population pass from consensus (in which there is a single major opinion) to polarization (in which there are two major opinions) and then to fragmentation (in which there are three or more major opinions).
  Early studies of BCMs assumed a fully-mixed population, in which any two agents can interact with each other, and later extensions incorporated network structure to encode which agents are allowed to interact with each other~~\cite{Weisbuch2004,Stauffer2004a,Fortunato2004,Amblard2004,Meng2018}. Many different modifications of the BCM model have appeared in the last few years, such as incorporating heterogeneous activity levels~\cite{li2023activity}, a utility-driven mechanism~\cite{siebenmorgen2026utility}, coevolving social variables~\cite{zimper2026clustering} and confidence bounds~\cite{li2025adaptive}, polyadic (i.e., ``higher-order") interactions~\cite{hickok2022}, adaptive polyadic interactions~\cite{agostinelli2026group}, smooth generalizations of confidence bounds~\cite{brooks2024sigmoidal}, interconnected multidimensional opinions~\cite{li2026bounded}, and random-time interactions~\cite{chu2026bounded}. 
Li~\cite{li2024generalizations} reviewed many generalizations of BCMs in her PhD thesis. 

It is difficult to analytically study ABMs, so researchers often develop mean-field (MF) approximations of them~\cite{volkening2025}. For BCMs, such MF models take the form of kinetic rate 
equations (typically in the form of integro-differential equations) that govern the evolution of continuous opinion densities~\cite{Ben-Naim2003,Toscani2006,Castellano2000,SlaninaLavicka2003,chu2023hypergraph}.
In these approximations, it is traditional to assume a fully-mixed population and hence that all agents can interact with each other. A kinetic MF description of a BCM is much easier to analyze than a BCM, as one can use tools from differential equations and their generalizations to gain insight into the dynamics~\cite{lorenz2007continuous,pineda2009noisy,goddard2022}. However, it is difficult to extend these MF descriptions to situations in which agents are connected to each other on a network~\footnote{{In this paper, we use the terms ``network'' and ``graph'' interchangebly.}}, especially if one seeks to derive an MF description in a mathematically rigorous manner.
 Researchers have heuristically derived MF descriptions of BCMs for certain families of networks, such as configuration-model networks~\cite{fennell2021generalized}, and analyzing these MF descriptions has yielded systematic insights about the dependence of the number and positions of ``opinion clusters" (i.e., sets of agents with similar opinions that are separated from other such sets of agents) on the confidence bound~\cite{dubovskaya2023analysis}.
 Additionally, several researchers have pointed out that BCM dynamics on networks can differ markedly from BCM dynamics on fully-mixed populations~\cite{Weisbuch2004,Stauffer2004a,Fortunato2004,Amblard2004,Gandica2010,Meng2018,qian2025explosive}. 
  To capture such effects analytically, rather than only through ABM simulations, it is important
  to generalize MF theories so that they retain information about network structure.

One approach to linking a network description with an associated continuum description is through the joint evolution of the opinion distribution and the probability that two agents with specified
opinions are adjacent to each other~\cite{favre2026continuum}. 
An alternative approach, which we employ in the present paper, is to link network descriptions with associated continuum descriptions using \emph{graph functions} (i.e., \emph{graphons})~\cite{lovasz2012large,borgs2017graphons}.

A graphon is a symmetric measurable function $W(x,y)$ whose values encode the probability that there is an edge between two nodes with graphon {positions} $x, y \in [0,1]$ (see Sec.~\ref{sec:W_theory}). 
In the limit of infinite network size,
the adjacency matrix of a large graph converges to a graphon. Many familiar network families---including Erd\H{o}s--R\'enyi (ER) networks, stochastic-block-model (SBM) networks, 
Watts--Strogatz (WS) networks{~\cite{watts1998collective}}, and power-law networks---admit closed-form graphon 
representations{~\cite{lovasz2012large,medvedev2014nonlinear,medvedev2014smallworld,bollobas2007phase,borgs2019}}.
Both graphon descriptions and MF descriptions assume that networks are infinitely large, so it is sensible to combine MF descriptions with graphon formalisms. 
Accordingly, there is a growing body of research literature that has used graphons (and their generalizations, such as ``graphops"~\cite{gkogkas2022graphop}) 
to extend MF approximations of dynamical processes to networks~\cite{backhausz2026graphons}.

One popular dynamical process to study on graphons using an MF approach is the Kuramoto model of coupled phase oscillators~\cite{kuramoto1975self,rodrigues2016kuramoto}. Researchers have proven many mathematical 
results---including convergence, existence, and uniqueness for broad graphon settings and for both dense and sparse graph limits---for Kuramoto models on graphons~\cite{chiba2016mean,gkogkas2022graphop,kaliuzhnyi2018mean}.
Although the Kuramoto model does not concern opinion evolution, its MF equation belongs to the same general family of integro-differential equations
as many MF equations of opinion dynamics
when one uses diffusive coupling~\footnote{See~\cite{bottcher2024complex} for a discussion of connections between Kuramoto models and opinion models on finite-size graphs.}, so we expect that many insights from Kuramoto models on graphons will be directly relevant to opinion models on graphons. {In these integro-differential equations, an \emph{interaction kernel} specifies how the state of an agent 
(e.g., its phase or its opinion) changes when it interacts with another agent.} Both
opinion models and Kuramoto models belong to {a larger family of models of ``alignment dynamics" (which also include models of flocking and swarming, such as the Cucker--Smale model~\cite{cucker2007emergent}, 
in which agents align their velocities, rather than their opinions). See Refs.~\cite{motsch2014, tadmor2021swarming,tadmor2023swarming, ayi2024large} for reviews of flocking, swarming, and alignment dynamics.}
Most mathematically rigorous studies of these topics assume that the interaction kernel is Lipschitz continuous. By contrast, the bounded-confidence kernel that we examine is discontinuous.
There are also kinetic descriptions of a variety of other opinion models on graphons~\cite{albi2017recent,loy2025essentials}, including linear consensus dynamics{~\cite{aletti2022opinion,lee2018consensus,prisant2024signed,prisant2025signed}}, Boltzmann models~\cite{during2023breaking,taricco2026boltzmann}, {opinion dynamics with media influence~\cite{during2026media},}
and opinion formation coupled to disease spread~\cite{ali2026graphon}. {Other researchers have 
examined optimal graphon control of collective dynamics~\cite{miller2026}{, generalized the Keller--Segal 
chemotaxis model to graphs~\cite{kim2026}, and generalized reaction--diffusion equations on graphs to graphons~\cite{zhang2026graphon}}.} {Additionally, a saturating-interaction opinion model with an attention parameter~\cite{bizyaeva2023nonlinear} was extended very recently to graphons by Xing \etal~\cite{xing2026nonlinear, xing2026graphons}, who showed that the bifurcation behavior on finite graphs 
that one samples from a graphon is approximated by bifurcations in the graphon model description.}

As far as we are aware, BCMs 
have not yet been studied using a graphon MF framework. In a BCM, interacting agents can change their opinions from an interaction only when their opinions differ by less than a confidence bound,
and the resulting interaction kernel in the integro-differential equations of an MF description is discontinuous
in the opinion variable~\cite{chu2023hypergraph}. 
D\"uring~\etal~\cite{during2023breaking} explicitly noted this situation for the
interaction function on graphons and set such models
aside because of their ensuing analytical difficulties.

In the present paper, we derive an MF equation for {the Deffuant--Weisbuch (DW) 
model~\cite{Deffuant2000,Weisbuch2002}}
on graphons and study its solutions (both analytically and numerically) on the graphon limits of several distinct network topologies. A kinetic MF description of the DW model with a {fully-mixed} population
was developed by Ben-Naim~\etal~\cite{Ben-Naim2003}, and it was subsequently generalized by Fennell~\etal~\cite{fennell2021generalized} to configuration-model networks with heterogeneous degree distributions.
In the present paper, we extend this DW MF theory 
to arbitrary
networks using a graphon framework. 
We obtain an MF integro-differential equation that
governs the evolution of an opinion density that depends on both opinions and graphon positions, with the network 
{topology} encoded via a graphon.
We evaluate our theory using {ABM} simulations on several well-studied synthetic graphs and on a real-world social network, and we thereby draw conclusions about the DW dynamics on large networks that one cannot obtain from the previous fully-mixed MF theory.

Our paper makes several
key contributions. First, we show analytically and verify numerically that the DW dynamics on \emph{degree-homogeneous} graphons---which are characterized by a constant \emph{degree function} and include ER graphons, $k$-nearest-neighbor graphons, and WS graphons---is identical to the DW dynamics on a complete graph corresponding to the fully-mixed population case.
This equivalence explains why researchers have reported qualitatively similar on their corresponding finite-size graphs, which are structurally distinct.
Second, we demonstrate that a graphon's degree function governs the DW dynamics, so the DW model behaves identically
  on all graphs, whether dense or sparse, that one samples from the same graphon. {The
  degree distributions of dense and sparse
  graphs differ from each other only by a scaling factor. The
  overall edge density of a graph 
  plays no role. In the large-network
  limit, the DW model evolves identically on graphs that 
  have the same degree distribution up to a scaling factor.}
Therefore, the MF equation on a graphon simultaneously describes an entire family of graphs and one can replace DW simulations on dense graphs, which are costly to generate and store, 
by DW simulations on much sparser graphs that one samples from the same graphon. For large graphs, which is our concern in the present paper, this insight applies both to individual simulations and to means
 across many simulations for sparse graphs and dense graphs with the same number of nodes (see Section~\ref{sec:PL}).
{Third, for the degree-heterogeneous graphons that we analyze---SBM graphs (which we examine both analytically and numerically) and power-law graphs (which we examine numerically)---we show that 
network topology speeds up convergence and detaches many small-degree nodes with extreme opinions from the dynamics.
The opinions of these extreme nodes freeze once their opinions differ from those of their neighbors by at least the confidence bound.
 This leads us to propose a refined notion of an ``opinion cluster" as a connected component with at least two nodes in an effective-interaction network. Fourth, we demonstrate numerically that the agent-based DW dynamics depend on network size and converge to the MF DW solution as a network becomes infinitely large. 
 Fifth, we separate this finite-size effect from an ensemble-averaging artifact. Because the DW dynamics converge to sharp opinion peaks whose positions differ across different realizations, on small graphs,
 the mean opinion density of the nodes across realizations 
 is systematically broader and shallower than the opinion density in any single graph.

Our paper proceeds as follows. In Section~\ref{sec:W_theory}, we summarize key elements of graphon theory. In Section~\ref{sec:MF_DW}, we review the DW model and derive an MF DW equation on graphons. 
In Section~\ref{sec:results}, we study
solutions of the MF DW equation on degree-homogeneous graphons, SBM graphons, power-law graphons, and a graphon that we construct from a real-world social network. 
In Section~\ref{sec:conclusion}, we summarize our results, discuss their implications and suggest ideas for future efforts.
The code to produce the results and figures of our paper, along with the data that it generates, are available at our repository~\cite{alina-repository}.


\section{Background about graphons}\label{sec:W_theory}

Graphon theory, which appeared originally in combinatorics and probability theory~\cite{lovasz2006,borgs2008,lovasz2012large,borgs2017graphons}, has become increasingly relevant in network science, as it can facilitate the analysis of large, finite-size networks with methods that were developed for continuous mathematical objects~\cite{medvedev2014nonlinear,avella2020centrality,vizuete2021laplacian}.

A graphons (i.e., a graph function) arises as the limit of a sequence of graphs as the graph size (i.e., number of nodes) becomes infinitely large~\cite{lovasz2012large,borgs2017graphons}. In this limit, the high-dimensional adjacency matrix of a graph becomes a continuous function that captures the graph's essential structure.
  A graphon is a bounded, symmetric, measurable function $W: [0,1]^{2} \to [0,1]$, where one can interpret $W(x,y)$ as the probability that there is an edge between two nodes with \emph{positions} $x,y \in [0,1]$.
A graphon position is not a quantity that one reads from a graph; it carries no geometric meaning and instead is a label that orders nodes so that the function $W$ captures all connection probabilities.
In Figure~\ref{fig:graphons}, we illustrate the convergence of the adjacency matrices of several common types of graphs converge to corresponding graphons in the limit of infinitely-large graphs.
 In Table~\ref{tab:graphon_representations}, we give the functional forms of these graphons. 
 This listof graphon types is certainly not exhaustive, and researchers continue to identify more
 analytically tractable graphons~\cite{moran2026ultrametric}.

\begin{figure*}[tbp]
    \centering
    \includegraphics[width=1\linewidth]{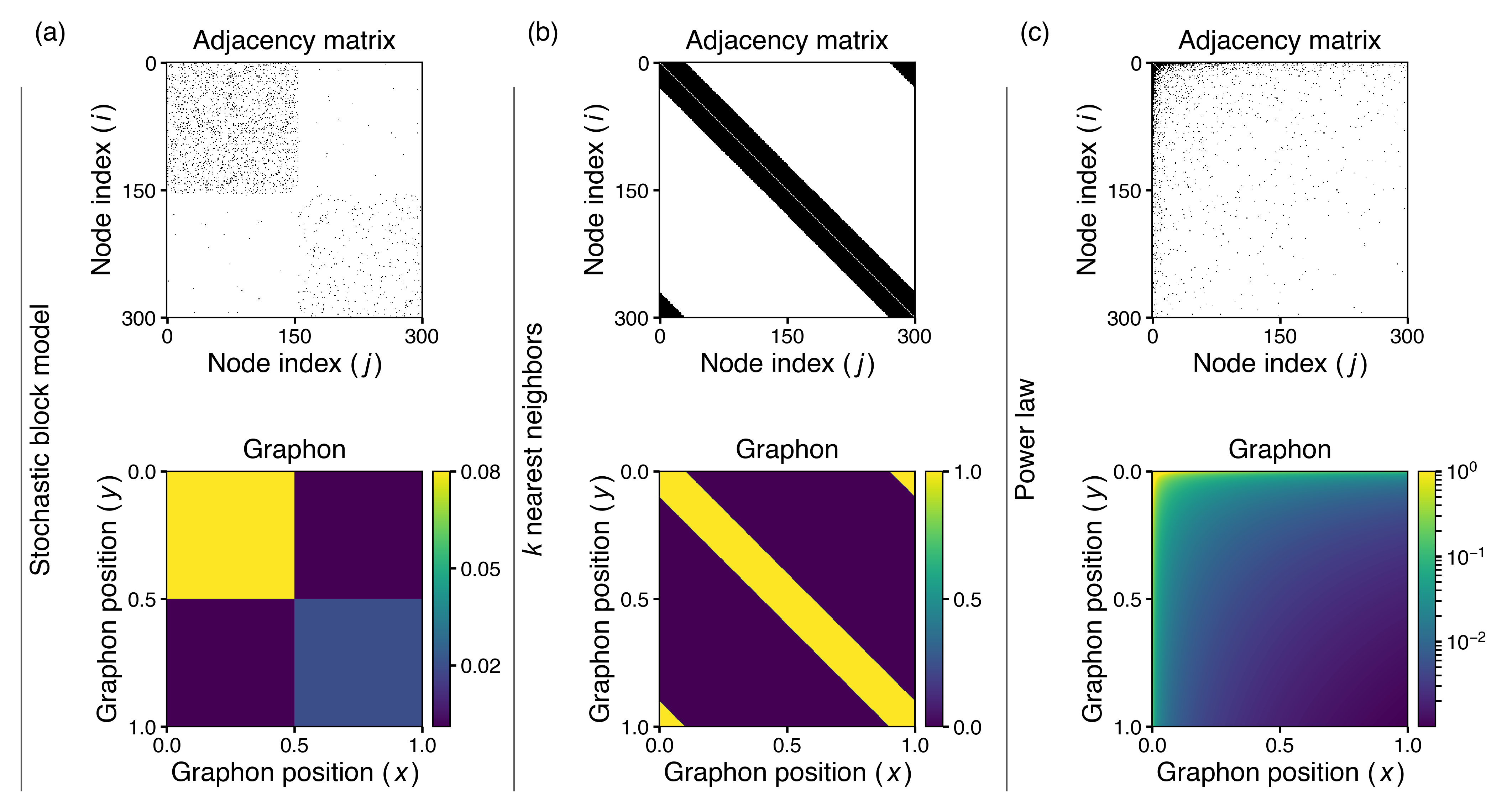}
    \caption{Example adjacency matrices of finite-size graphs (with $N = 300$ nodes) and the corresponding graphon functions for (a) a stochastic-block-model (SBM) graph with block probabilities $p_{11} = 0.08$, $p_{22} = 0.02$, and $p_{12} = 0.001$, (b) a $k$-nearest-neighbor ($k$-NN) graph with $r = 0.1$ (where $r$ is the maximum circular distance at which nodes are adjacent, as indicated in~Table~\ref{tab:graphon_representations}), and (c) a power-law graph that we sample from the graphon $W^{\mathrm{PL}}(x,y) = \min\bigl\{1,\,C(xy)^{-\alpha}\bigr\}$ with $C = 0.001$ and $\alpha = 0.9$.}
    \label{fig:graphons}
\end{figure*}

\begin{table*}
\begin{tabular}{|c|c|c|}
\hline
Graph & Graphon & Location of the definition\tabularnewline
\hline
\hline
Erd\H{o}s--R\'enyi (ER) & $W^{\mathrm{ER}}(x,y) = p$ & {Sec.~\ref{sec:degree_homog}}\tabularnewline
\hline
Stochastic block model (SBM) & $W^{\mathrm{SBM}}(x,y) = p_{11}\,\mathbf{1}_{\{x,y < \tfrac{1}{2}\}} + p_{22}\,\mathbf{1}_{\{x,y\geq\tfrac12\}} + p_{12}\,\mathbf{1}_{\{(x - \tfrac{1}{2})(y - \tfrac{1}{2}) < 0\}}$ & {Eq.~\eqref{eq:SBM_W}}\tabularnewline
\hline
Power law (PL) & $W^{\mathrm{PL}}(x,y) = \min\bigl\{1,\,C(xy)^{-\alpha}\bigr\}$ & {Eq.~\eqref{eq:PL_graphon}}\tabularnewline
\hline
$k$ nearest neighbor ($k$-NN) & $W^{k\text{-}\mathrm{NN}}(x,y) = \mathbf{1}_{\{\min\{|x - y|,\,1 - |x - y|\}\leq r\}}$ & {Eq.~\eqref{eq:KNN_graphon}}\tabularnewline
\hline
Watts--Strogatz (WS) & $W^{\mathrm{WS}}(x,y) = (1 - p)\,W^{k\text{-}\mathrm{NN}}(x,y) + p\,(1 - W^{k\text{-}\mathrm{NN}}(x,y))$ & {Eq.~\eqref{eq:WS_graphon}}\tabularnewline
\hline
\end{tabular}
\caption{Graphons for several well-known types of graphs.}
\label{tab:graphon_representations}
\end{table*}

We sample a random graph $\mathcal{G}(N,W)$ with $N$ nodes from a graphon $W$ by associating each node ${i}$ of $\mathcal{G}(N,W)$ with an independent random value ${X_i}\sim \text{Uniform}(0,1)$ and including 
the edge $(i,j)$ independently with probability $W(X_i,X_j)$. We then obtain the adjacency matrix $A = (A_{ij})$ by drawing $A_{ij}\!\!\!\mid\!\!\! X_1,\ldots,X_N \sim \mathrm{Bernoulli}\bigl(W(X_i,X_j)\bigr)$ and setting $A_{ji} = A_{ij}$, 
with $A_{ii} = 0$ typically.

The \emph{degree function} 
\begin{equation}
	d_{W}(x) = \int_{0}^{1}W(x,y)\,dy
\end{equation}
of a graphon generalizes the degree distribution of a graph. The 
edge density $\gamma$ of a graphon is 
\begin{equation}
	\gamma = \int_{0}^{1}\int_{0}^{1}W(x,y)\,dx\,dy\,.
\label{eq:gamma_graphon}
\end{equation}
The expected mean degree of a sampled graph is then
\begin{equation}
	\mathbb{E}[\deg] = (N - 1)\iint_{[0,1]^2} W(x,y)\,dx\,dy = (N - 1)\gamma\,.
\end{equation}
The expected mean degree scales linearly with $N$, so
the graph $\mathcal{G}(N,W)$ is dense. With more complicated mathematical machinery, one can extend graphon theory to sparse graphs using generalizations such as $L^p$ graphons~\cite{borgs2019}.

To model sparse graphs, one can introduce a sparsification
factor $\eta_N \to 0$ and sample a graph according to \mbox{$A_{ij} \mid X_1,\ldots,X_N \sim \mathrm{Bernoulli}\bigl(\eta_N W(X_i,X_j)\bigr)$}, where one scales 
the probability that an edge $i \sim j$ exists by the factor $\eta_N$. For example, when
$\eta_N = C/N$, the expected degree 
\begin{equation}
	\mathbb{E}[\deg(i)\mid X] = \sum_{j\neq i} \eta_N W(X_i,X_j)\approx C d_W = O(1)
\label{eq:sparse_sampling}
\end{equation}
of a node $i$ is finite. Although the dense and sparse graphs that one samples from the same graphon have different mean degrees, their normalized degree distributions---which we normalize by the number of nodes in a graph---are similar and are determined by the graphon degree function $d_W$. In Figure~\ref{fig:PL_degree_CCDF}, we compare the degree distributions of dense and sparse graphs that we sample from the power-law graphon in Table~\ref{tab:graphon_representations} to the theoretical degree function of the corresponding graphon. One can see that they almost match,
 illustrating that the sampling procedure faithfully reproduces the graphon's prescribed degree {distributions} 
 in both dense and sparse regimes.

\begin{figure}[tbp]
    \centering
    \includegraphics[width=\linewidth]{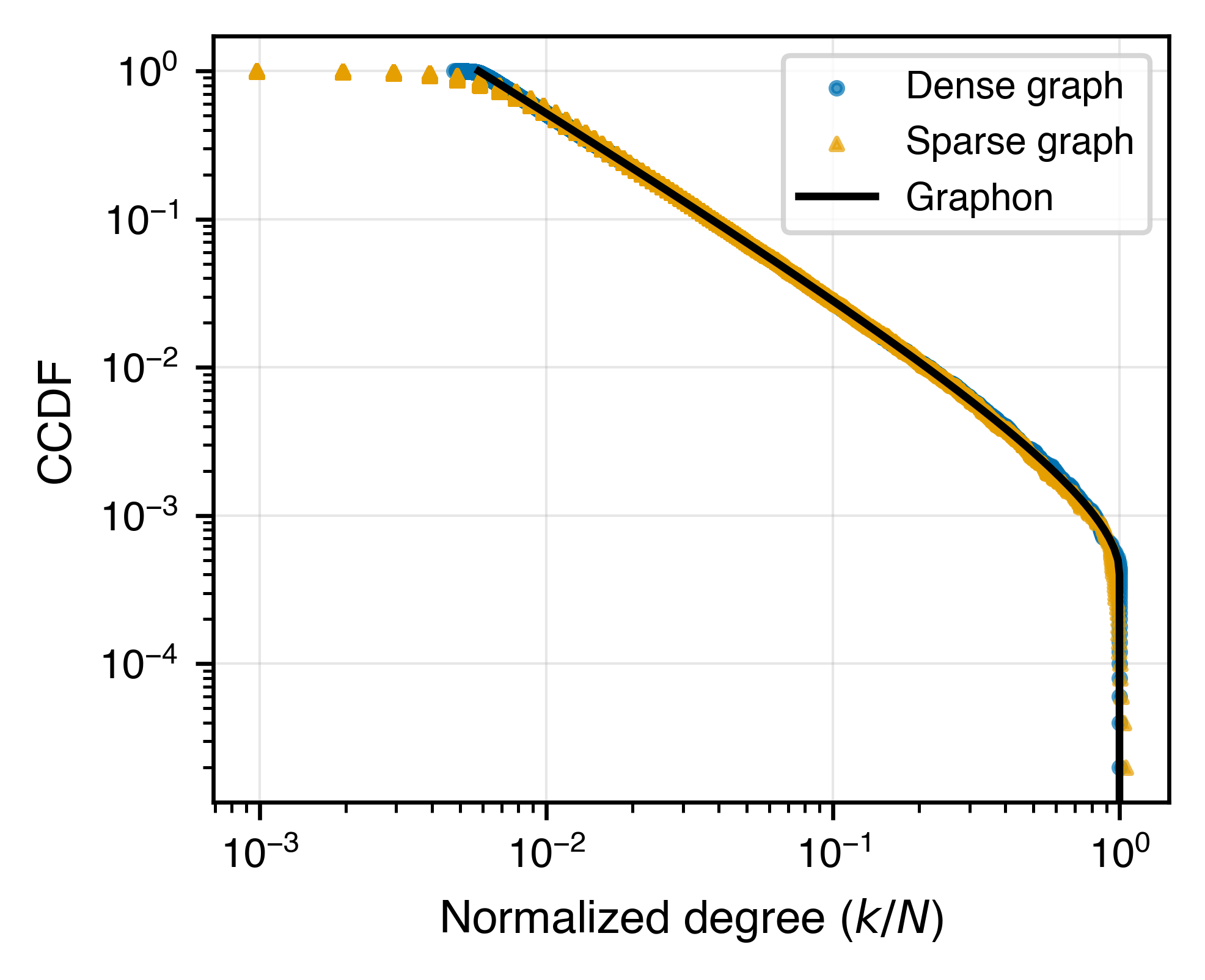}
    \caption{{The complementary} cumulative distribution function
    (CCDF) of the degree distribution, normalized by the number of nodes in the graphs, on base-$10$ logarithmic axes for graphs
    that we sample from the power-law graphon $W^{\mathrm{PL}}$ in Table~\ref{tab:graphon_representations} with
   $C = 0.001$ and $\alpha = 0.9$. The blue circles indicate the CCDF of a dense graph with
    $N = 5\times10^{4}$ nodes, and the
    orange triangles indicate the CCDF of a sparse graph with $N = 5\times10^{4}$ nodes
    that we sample from 
    $W^{\mathrm{PL}}$ with the sparsification factor
    $\eta_N = 0.02$. The black curve is the CCDF of the graphon degree function $d_W(x)$. The three distributions are almost the same, illustrating
    that one can use the graphon degree function to describe the degree distributions of both dense graphs and sparse graphs.}
    \label{fig:PL_degree_CCDF}
\end{figure}

As we will show in Section~\ref{sec:MF_DW}, the fact that $W(X_i, X_j)$ determines the probability that there is an edge between nodes allows us to incorporate a graphon into our MF description of the DW model on large graphs.


\section{A mean-field Deffuant--Weisbuch (DW) model on
graphons}\label{sec:MF_DW}

In this section, we derive an MF equation that approximates
  the DW model for a broad class of networks that one can describe in terms of graphons.
  For some networks, such as the ones in
  Table~\ref{tab:graphon_representations}, the graphon has a known closed form.
  For other networks, one can infer a graphon from an observed
  graph using graphon-estimation methods~\cite{olhede2014network,gao2021minimax,borgs2017graphons}.
   See, for example, the Facebook egocentric network (i.e., ``ego network") in Section~\ref{egonet}. Our framework applies
  to both types of networks.

The DW model~\cite{Deffuant2000,Weisbuch2002} on a graph describes the opinion dynamics of a population of $N$ agents, which we index by $i \in \{1, \ldots, N\}$ and have a continuous-valued opinion $u_i\in[0,1]$.
Agents that are adjacent to each other on the graph can interact with each other and potentially adjust their opinions as a result of those interactions.
At each discrete time, one chooses a pair of adjacent agents, $i$ and $j$, uniformly at random.
 If their opinionsare sufficiently close to each other (i.e., within the confidence bound $\varepsilon\in(0,1]$, so that {$|u_i - u_j| < \varepsilon$}), they compromise their opinions using the update rule
\begin{align}
\label{dw-classical}
  	u_i &\mapsto u_i + \mu(u_j - u_i)\,, \notag \\
	u_j &\mapsto u_j + \mu(u_i - u_j)\,,
\end{align}
where the ``convergence parameter" $\mu\in(0,1/2]$ controls how much the agents change their opinions. When $\mu = 1/2$, agents $i$ and $j$ compromise completely by changing their opinions to the mean of their prior opinions.
If the difference between the opinions of agents $i$ and $j$ {is at least} the confidence bound, they do not change their opinions.

We now derive our MF approximation of the DW model. Consider a large graph with a set $V$ of nodes and a set $E$ of edges, where $N = |V|$ is the number of nodes. 
We assume that the graph has a known graphon $W$, which can arise either because one samples the graph from $W$ or because one estimates $W$
from the graph using a graphon-estimation method~\cite{gao2021minimax,borgs2017graphons} (as we do in Section~\ref{egonet} for a real-world network).

{Suppose that we can group the network nodes in classes that we denote by the labels $x\in [0,1)$, such that (1) the nodes are statistically interchangeable within each class and 
 (2) we can approximate the probability that there is an edge between nodes in classes $x$ and $y$ by a single value $W_{xy}$. {The weak regularity lemma~\cite{frieze1999,szemeredi1978} guarantees that one can always satisfy assumption~(2) approximately for a large, dense graph (i.e., a graph with $\mathcal{O}(N^2$) edges). Specifically, for any desired accuracy, one can partition the set of nodes of graphs into an $N$-independent 
 number of equal-sized classes 
 such that the step function with values $W_{xy}$ for steps $(x, y)$ approximates the adjacency matrix of the graph in the cut norm~\cite{lovasz2012large}.}
  One uses the same two assumptions in methods to fit a graphon 
 to a single observed graph (e.g., using a graph-histogram method~\cite{olhede2014network}), so our analysis works for any graph for which one can estimate a graphon.}

{We partition the interval {$[0,1)$} into subintervals $\Delta_k = [k\Delta x,(k + 1)\Delta x)$ of fixed width $\Delta x$, with $k \in \{0,\ldots,1/\Delta x - 1\}$~\footnote{{When choosing $\Delta x$, we ensure that 
$1/\Delta x \in \mathbb{N} = \{1, 2, \ldots \}$.}}, so $x = k\Delta x$ is the class label that corresponds to subinterval $[x, x + \Delta x)$. 
We assume that the classes have equal sizes, so each class has $N\Delta x$ nodes. We define a density $\rho_{x}(u,t)$ such that, in the limit $du \to 0$, the quantity $\rho_x(u,t)\,du$ is the probability that a node from the class 
$[x,x + \Delta x)$ has an opinion in the interval $[u,u + du)$ at time $t$. Our task is now to derive a governing equation for $\rho_{x}(u,t)$.}

Following the approach of Fennell \etal~\cite{fennell2021generalized}, we determine the expected change in the number of nodes from $[x,x + \Delta x)$ with an opinion in
$[u,u + \Delta u)$ during a time interval $dt$ using the equation
\begin{widetext}
\begin{align}
	N\Delta x\bigl[\rho_{x}(u,t + dt) - \rho_{x}(u,t)\bigr]du &= \text{(number of nodes from $[x,x + \Delta x)$ that enter the interval $[u,u + \Delta u)$)} \nonumber\\
			&\quad - \text{(number of nodes from $[x,x + \Delta x)$ that leave the interval $[u,u + \Delta u)$)}\,.
\label{eq:1}
\end{align}
\end{widetext}
The probability that we select a node from $[x,x + \Delta x)$ for an
interaction with a node from $[y,y + \Delta y)$ is
$W_{xy}N\Delta y/|E|$. 
It is more convenient to describe this probability using the graph density, and we thus write
$2W_{xy}\Delta y/(\gamma N)$, where $\gamma = 2|E|/N^{2}$ is the edge density of a graph. 
The proportion of nodes from the interval $[y,y + \Delta y)$ that can move a node with current
opinion $v$ into the interval $[u,u + du)$ is $\rho_{y}(v + (u - v)/\mu,t)\,du/\mu$. 
We multiply the edge-selection probability $2W_{xy}\Delta y/(\gamma N)$
 by the proportion $\rho_{y}(v + (u - v)/\mu,t)\,du/\mu$
{of nodes from the interval $[y, y + \Delta y)$ that can move a node with opinion $v$ into
the interval $[u, u + du)$. We then multiply by the number $N\Delta x\,\rho_{x}(v,t)\,dv$ of nodes
from $[x,x + \Delta x)$ with an opinion in $[v,v + dv)$, integrate over all $v$ that satisfy
$|u - v| < \varepsilon\mu$,} and {sum} over all intervals
$[y,y + \Delta y)$ with $y = l\Delta y$ and $l \in \{0,1, \ldots,1/\Delta y - 1\}$.
{The result is} the expected number of nodes from $[x,x + \Delta x)$
that enter $[u,u + \Delta u)$ during the time interval $dt$. This expected number is
\begin{widetext}
\begin{equation}
	\sum_{l = 0}^{(1/\Delta y) - 1}\dfrac{2W_{xy}\Delta y}{\gamma N}\int_{|u - v| < \varepsilon\mu}\rho_{y}\!\bigl(v + \tfrac{1}{\mu}(u - v),t\bigr)\tfrac{1}{\mu}N\Delta x\,\rho_{x}(v,t)\,dv\,.
\label{eq:moving_in}
\end{equation}
\end{widetext}
We use the same argument and obtain
the expected number of nodes that leave the interval
$[u,u + \Delta u)$ by replacing $\rho_{y}(v + \tfrac{1}{\mu}(u - v),t)/\mu$ by $\rho_{y}(v,t)$ and replacing $\rho_{x}(v,t)$ by $\rho_{x}(u,t)$ in Eq.~\eqref{eq:moving_in}. 
Substituting {these expected numbers of nodes that enter and 
leave the interval $[u,u + \Delta u)$} into Eq.~\eqref{eq:1} yields
\begin{widetext}
\begin{align}
	N\bigl[\rho_{x}(u,t + dt) - \rho_{x}(u,t)\bigr] &= \sum_{l = 0}^{(1/\Delta y) - 1}\dfrac{2W_{xy}\Delta y}{\gamma}
\Biggl[\int_{|u - v| < \varepsilon\mu}\rho_{y}\!\bigl(v + \tfrac{1}{\mu}(u - v),t\bigr)\tfrac{1}{\mu}\rho_{x}(v,t)\,dv \nonumber\\
	&\qquad \qquad \qquad \qquad \qquad -\int_{|u - v| < \varepsilon}\rho_{y}(v,t)\,\rho_{x}(u,t)\,dv\Biggr] \,.
\label{eq:2}
\end{align}
\end{widetext}

Let the time increment be $dt = 2/N$. In dimensionless time units, each node interacts once on average in a single time unit.
(The factor of $2$ arises from the fact that each interaction involves two nodes.)
First, we divide both sides of Eq.~\eqref{eq:2} by $dt = 2/N$ and let $N\to\infty$ for {fixed 
widths $\Delta x$ and $\Delta y$}. In this first limit, every class has $N\Delta x\to\infty$ nodes and the expected change {in Eq.~\eqref{eq:2}}
becomes a deterministic rate of change.
Second, we let the widths $\Delta x \to 0$ and $\Delta y \to 0$. In this second limit, the number of classes becomes infinite and the class-level quantities become functions of the continuous graphon positions $x$ and $y$. 
The probability $W_{xy}$ of an edge between a node in class $x$ and a node in class $y$ is the mean of $W$ over the cell $[x,x + \Delta x)\times[y,y + \Delta y)$, so $W_{xy} \to W(x,y)$ as $(\Delta x,\Delta y) \to (0, 0)$.
Likewise, the class density $\rho_{x}(u,t)$ becomes $\rho(u,x,t)$ {(so that $\rho(u,x,t)$ is the continuous analogue of discrete $\rho_{x}(u,t)$)}, and the sum $\sum_{l = 0}^{1/\Delta y - 1}W_{xy}\Delta y$ 
becomes the integral $\int_{0}^{1}W(x,y)\,dy$. 
Equation~\eqref{eq:2} then becomes the integro-differential equation
\begin{widetext}
\begin{align}
	\dfrac{\partial \rho(u,x,t)}{\partial t} &= \dfrac{1}{\int_{0}^{1}\!\int_{0}^{1}W(x,y)\,dx\,dy}\int_{0}^{1}W(x,y)\,dy\Biggl[\int_{|u - v| < \varepsilon\mu}\rho\!\bigl(v+\tfrac{1}{\mu}(u - v),y,t\bigr)\tfrac{1}{\mu}\rho(v,x,t)\,dv \nonumber\\
		&\qquad \qquad \qquad \qquad \qquad \qquad \qquad \qquad \quad - \int_{|u - v| < \varepsilon}\rho(v,y,t)\,\rho(u,x,t)\,dv\Biggr] \,.
\label{eq:MF_graphon}
\end{align}
\end{widetext}
Equation~\eqref{eq:MF_graphon} is a kinetic MF equation that describes the DW dynamics on an arbitrarily large graph through its graphon $W(x,y)$. By resolving the opinion distribution at each graphon position $x$, the density 
$\rho(u,x,t)$ tracks how nodes with degree $d_W(x)$ and opinion $u$ evolve with time.

The MF DW equation~\eqref{eq:MF_graphon} has several
advantages over ABM simulations. It allows one to analyze DW dynamics on a variety of graphs using tools from differential equations and integro-differential equations.
It can also replace computationally costly simulations on large networks, for which even storing an adjacency matrix can be problematic. {A dense graph has order $N^{2}$ edges. For example, our dense power-law graph 
with $N = 5\times10^{4}$ nodes has about $2.7\times10^{7}$ edges. Its adjacency matrix has $N^{2} = 2.5\times10^{9}$ entries.}
In Section~\ref{sec:PL}, we discuss the practical consequences of this issue for power-law graphs (see Table~\ref{tab:PL_graph_stats}).
Equation~\eqref{eq:MF_graphon} resolves the opinion density using the graphon position $x$, so it tracks how nodes of different degrees evolve separately, and it thereby reveals which classes of nodes populate which opinion clusters. Such detail is invisible to MF descriptions from fully-mixed networks.


\subsection*{Marginal opinion density $\tilde{\rho}(u,t)$}
\label{sec:marginal_density}

To obtain the density of all nodes with opinion $u$ (i.e., without regard to their degrees), we marginalize over the {graphon position $x$} to obtain a marginal (i.e., aggregated) density $\tilde{\rho}(u,t)$. The probability density that a
node of a network has opinion $u$ at time $t$ is thus
\begin{equation}
	\tilde{\rho}(u,t) \;=\; \int_{0}^{1}\rho(u,x,t)\,dx\,.
\label{eq:Ptilde_def}
\end{equation}
Integrating both sides of Eq.~\eqref{eq:MF_graphon} over $x\in[0,1]$ and exchanging the order of integration yields
\begin{widetext}
\begin{align}
	\dfrac{\partial \tilde{\rho}(u,t)}{\partial t} &= \dfrac{1}{\gamma}\int_{|u - v| < \varepsilon\mu}\dfrac{1}{\mu}\left[\int_{0}^{1}\!\!\int_{0}^{1}W(x,y)\,\rho\!\left(v + \tfrac{u - v}{\mu},y,t\right)\rho(v,x,t)\,dy\,dx\right]dv\nonumber\\
		&\quad - \dfrac{1}{\gamma}\int_{|u - v| < \varepsilon}\left[\int_{0}^{1}\!\!\int_{0}^{1}W(x,y)\,\rho(v,y,t)\,\rho(u,x,t)\,dy\,dx\right]dv\,,
\label{eq:MF_graphon_marginal}
\end{align}
\end{widetext}
where $\gamma = \int_{0}^{1}\!\int_{0}^{1}W(x,y)\,dx\,dy$ is the graph density.

The marginal density $\tilde{\rho}(u,t)$ is the graphon counterpart of the opinion density in the fully-mixed MF equation{~\eqref{eq:MF_fully_mixed} below}. The fully-mixed MF equation is itself a special case of 
Eq.~\eqref{eq:MF_graphon}; one obtains it by using the complete graphon $W(x,y) = 1$. Therefore, one can {directly compare the marginal density $\tilde{\rho}(u,t)$ of a graphon to 
the opinion density $\rho^{\mathrm{FM}}(u,t)$ that solves the fully-mixed MF equation~\eqref{eq:MF_fully_mixed}}. This comparison isolates the effect of network topology on the DW dynamics.


\section{Effects of network topology on opinion-cluster formation}\label{sec:results}

We solve the MF equation~\eqref{eq:MF_graphon_marginal} on several well-studied graphons and examine how network topology shapes the resulting opinion distributions.

As a baseline for our comparisons, we first recap the asymptotic behavior of the DW model on a fully-mixed population. As time $t \to \infty$,
the density of nodes with opinion $u$ converges to a finite number of delta-function peaks, which constitute ``opinion clusters''. The value of the confidence bound $\varepsilon$ determines the number 
and the positions of the peaks through the so-called ``$1/(2\varepsilon)$ rule''~\cite{pineda2009noisy,lorenz2005stabilization,dubovskaya2023analysis}. Starting from a uniform distribution of initial opinions, 
this rule states that theexpected number of peaks is approximately $\lfloor 1/(2\varepsilon)\rfloor$. {More generally, as discussed by Lorenz~\cite{lorenz2007continuous}, the convergence
parameter $\mu$ primarily affects the rate at which the dynamics converges to a steady state with these peaks \footnote{{However, in extensions of the DW model, 
$\mu$ can play a more substantial role than it does in the baseline DW model. For instance, in BCMs with extremists, changing $\mu$ alters the steady-state opinion profile (e.g., consensus at a moderate opinion, 
consensus at an extreme opinion, or a polarized state) and not merely the convergence time scale~\cite{deffuant2006comparing}.}}}
Therefore, we fix $\mu = 1/2$ throughout the present paper and report all of our results in terms of $\varepsilon$.


\subsection{Degree-homogeneous graphons}\label{sec:degree_homog}

In general, Eq.~\eqref{eq:MF_graphon_marginal} is not closed with respect to $\tilde{\rho}$. However, in some special cases, one can reduce it to functionals of $\tilde{\rho}$ alone. The simplest example is the constant graphon 
$W(x,y) = p$, where $p$ is the probability that there is an edge in a $G(N,p)$ ER
random graph. In this case, the kernel factors out of the double integrals, so Eq.~\eqref{eq:MF_graphon_marginal} reduces to
\begin{widetext}
\begin{align}
	\dfrac{\partial \tilde{\rho}(u,t)}{\partial t} &= \int_{|u - v| < \varepsilon\mu}\dfrac{1}{\mu}\tilde{\rho}\!\left(v + \tfrac{u - v}{\mu},t\right)\tilde{\rho}(v,t)\,dv - \int_{|u - v| < \varepsilon}\tilde{\rho}(v,t)\,\tilde{\rho}(u,t)\,dv \,,
\label{eq:MF_fully_mixed}
\end{align}
\end{widetext}
which is the original DW MF equation (see Eq.~\eqref{eq:MF_fully_mixed}) that one derives by assuming a fully-mixed population. 
The complete graphon $W(x,y) = 1$, which one uses for fully-mixed populations, is naturally one of these special cases.
The very strong similarity between the DW dynamics on ER graphs and fully-mixed populations was discussed in~\cite{fennell2021generalized, Meng2018}.

Equation~\eqref{eq:MF_fully_mixed} applies to all graphons that are characterized by a constant degree function. This class of graphons is much broader than {the class of ER graphons}.
We say that a graphon $W(x,y)$ is \emph{degree-homogeneous} if its degree function is constant, which entails that
\begin{equation}
	d_W(x) \;:=\; \int_{0}^{1}W(x,y)\,dy \;=\; C \quad\text{for all }x\in[0,1]\,.
\label{eq:constant_degree}
\end{equation}

For any graphon that satisfying Eq.~\eqref{eq:constant_degree} and any $x$-independent initial condition $\rho(u,x,0) = \hat{\rho}(u,0)$, the solution of Eq.~\eqref{eq:MF_graphon} remains $x$-independent for all times $t\geq 0$. 
Consequently, the marginal density $\tilde{\rho}(u,t)$ equals
this $x$-independent profile and satisfies Eq.~\eqref{eq:MF_fully_mixed}, as is the case for a fully-mixed population.
To see this, suppose that the density $\rho$ does not depend on $x$ at some time $t$. That is, $\rho(u,x,t) = \hat{\rho}(u,t)$ at some time $t$.
Inserting $\rho(u,x,t) = \hat{\rho}(u,t)$ into the right-hand side of Eq.~\eqref{eq:MF_graphon} yields
\begin{widetext}
\begin{equation}
	\dfrac{\partial \rho(u,x,t)}{\partial t} = \int_{|u - v| < \varepsilon\mu}\dfrac{1}{\mu}\hat{\rho}\!\left(v + \tfrac{u - v}{\mu},t\right)\hat{\rho}(v,t)\,dv - \int_{|u - v| < \varepsilon}\hat{\rho}(v,t)\,\hat{\rho}(u,t)\,dv \,,
\label{eq:MF_graphon_homogeneous}
\end{equation}
\end{widetext}
which is independent of $x$. Therefore, the dynamics preserves $x$-independence and $\rho(u,x,t) = \hat{\rho}(u,t)$ for all times $t\geq 0$. Because $\hat{\rho}$ does not depend on $x$, the marginal density 
satisfies $\tilde{\rho}(u,t) = \int_{0}^{1}\rho(u,x,t)\,dx = \hat{\rho}(u,t)$, so Eq.~\eqref{eq:MF_graphon_homogeneous} is precisely Eq.~\eqref{eq:MF_fully_mixed} for $\tilde{\rho}$. Therefore, the DW dynamics on any degree-homogeneous graphon is identical to the dynamics for fully-mixed populations, provided the initial opinion distribution is independent of the graphon position. This is not surprising if we consider the method to select nodes for an interaction in the
traditional DW model on graphs. One chooses an edge uniformly at random at each discrete time, and its two attached nodes then interact and potentially update their opinions.
If every node of a graph has the same expected degree, the edge density does not play a role.

Another example of a degree-homogeneous graphon is the \textit{$k$-nearest-neighbor ($k$-NN) graphon} in Table~\ref{tab:graphon_representations}.
The $k$-NN graphon uses the circular distance $d_{\circ}(x,y) = \min\{|x - y|,\,1 - |x - y|\}$ on $[0,1]$ and is defined as
\begin{equation}
    W^{k\text{-}\mathrm{NN}}(x,y) = \mathbf{1}_{\{d_{\circ}(x,y) \leq r\}}\,,
    \label{eq:KNN_graphon}
\end{equation}
where $r \in (0, \tfrac{1}{2}]$. Its degree function is $d_W(x) = 2r$ for all $x$.

Less intuitively, the \textit{Watts--Strogatz (WS) graphon} also satisfies Eq.~\eqref{eq:constant_degree}. The Watts--Strogatz (WS) graphon is 
\begin{equation}
	W^{\mathrm{WS}}(x,y) = (1-p)\,W^{k\text{-}\mathrm{NN}}(x,y) + p\bigl(1 - W^{k\text{-}\mathrm{NN}}(x,y)\bigr)\,,
\label{eq:WS_graphon}
\end{equation}
where $p \in [0,1]$ is the rewiring probability. Its degree function is $d_W(x) = 2r(1 - 2p) + p$, which
is independent of $x$. Therefore, although 
WS graphs have heterogeneous degree distributions, they converge in the infinite-size limit to a degree-homogeneous graphon. Therefore, for WS graphons, the rewiring probability $p$ does not play any role in the long-time dynamics. 
The DW dynamics on the whole family of WS graphons is identical to those for the fully-mixed solution for any value of $p$.

We now numerically simulate the MF DW equation~\eqref{eq:MF_graphon} on the $k$-NN, WS, and complete graphons.
 We start from uniform initial conditions $\rho(u,x,0) = 1$ for all $x$.
 In the most typical initial condition 
in studies of DW dynamics on graphs, one draws all initial opinions from a uniform distribution on the opinion space,
so a node's initial opinion is uncorrelated with its location in a network. Similarly, the uniform random initial condition (i.e., $\rho(u,x,0) = 1$ for all $x$) for the MF DW equation, 
which we use throughout the present study, are also an
$x$-independent initial condition.

 {To solve Eq.~\eqref{eq:MF_graphon} numerically, we adapt the scheme that Lorenz~\cite{lorenz2007continuous,lorenz2007thesis} developed for the fully-mixed 
 MF DW equation~\eqref{eq:MF_fully_mixed}. Lorenz discretized the opinion space into classes and rewrote~\eqref{eq:MF_fully_mixed}
 as a discrete-time Markov chain whose states are the opinion classes and whose transition probabilities are the probabilities that an interaction moves opinion mass from one class to another. 
 For our numerical computations, we} extend this scheme to a density that also depends on graphon position.
 We divide the opinion space $[0,1]$ into $N_u = {\lfloor 200/\varepsilon\rfloor}$ opinion classes, discretize the graphon positions $x,y \in [0,1]$ on a uniform {grid}, and rewrite Eq.~\eqref{eq:MF_graphon}}
 as a Markov chain {whose states are the discretized $(u,x)$ classes. The integrals over $v$ on the right-hand side of Eq.~\eqref{eq:MF_graphon} become sums over opinion classes, and the integral over 
 $y$ becomes a sum over the grid of graphon positions. The resulting terms are the transition} rates for mass that enters and leaves a given $(u,x)$ class. {We integrate the resulting system of ordinary differential equations 
 for the class masses using the adaptive solver \texttt{ode113} in MATLAB.} In Figure~\ref{fig:Ptot_kNN_WS_complete}, we show the solutions of the MF DW equation{~\eqref{eq:MF_graphon}} for our degree-homogeneous graphons and thereby illustrate that they have indistinguishable time dynamics.

\begin{figure*}[tbp]
    \centering
    \includegraphics[width=\linewidth]{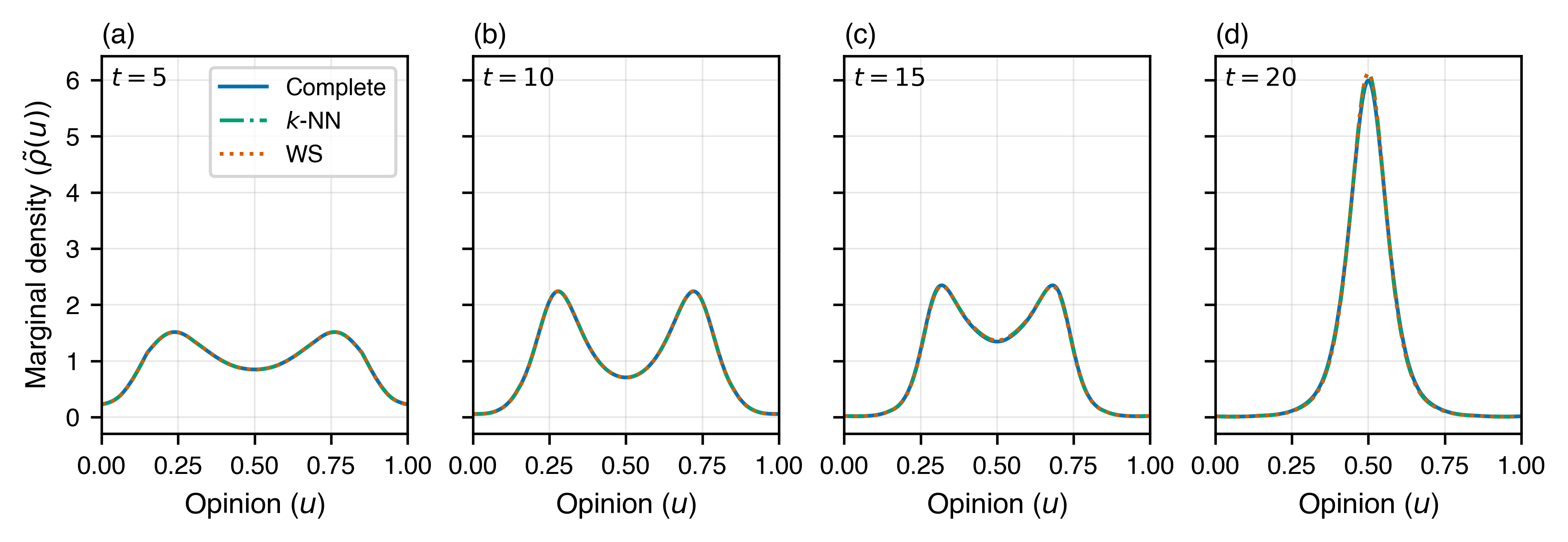}
    \caption{Marginal opinion density $\tilde{\rho}(u,t)$ at times $t = 5$, $t = 10$, $t = 15$, and $t = 20$ for the complete graphon, the $k$-NN graphon (with $r = 0.1$, 
    where $r$ is the maximum circular distance at which nodes are adjacent, as indicated in~Table~\ref{tab:graphon_representations}), and the WS graphon (with $r = 0.1$ and $p = 0.2$) for the confidence 
    bound $\varepsilon = 0.3$. All three graphons have constant degree functions, and accordingly their opinion dynamics are indistinguishable.}
    \label{fig:Ptot_kNN_WS_complete}
\end{figure*}

Prior studies have illustrated that DW dynamics on structurally distinct networks can produce qualitatively similar outcomes~\cite{Weisbuch2002,Fortunato2004,Meng2018}. Our analysis explains the similarities among networks whose graphon limits are degree-homogeneous: in the limit of infinitely large graphs, all such networks must have identical DW dynamics for initial conditions that do not depend on graphon position.


\subsection{Stochastic-block-model (SBM) graphons}\label{sbm-sims}

In the present subsection and in Sections~\ref{sec:PL} and~\ref{egonet}, we examine
heterogeneous networks for which topology introduces new effects in the DW dynamics.

We first consider SBMs~\cite{newman2018networks,holland1983stochastic},
which are the simplest random-graph models with
community structure~\cite{peixoto2019bayesian,fortunato2027}. We consider SBM graphons---and the graphs that one samples from them---in which 
different communities (i.e., dense sets of nodes that are connected sparsely to other dense sets of nodes) have different mean degrees.

We start by deriving an MF DW equation for SBMs with $n$ equal-sized blocks.
The $n$-block SBM graphon, which is a ``step graphon" (i.e., it is constant on each block of a finite-grid partition of the graphon domain), 
partitions the graphon domain into $n$ equal-length intervals $B_k = [\tfrac{k - 1}{n},\,\tfrac{k}{n})$ for $k \in \{1,\ldots,n\}$. This graphon is
\begin{equation}
	W^{\mathrm{SBM}}(x,y) \;=\; \sum_{k,\ell = 1}^{n} p_{k\ell}\,\mathbf{1}_{B_k}(x)\,\mathbf{1}_{B_\ell}(y)\,, \quad p_{\ell k} = p_{k\ell}\,,
\label{eq:SBM_W_general}
\end{equation}
where $p_{kk}$ is the intra-block edge probability and $p_{k\ell}$ (with $k\neq\ell$) is the inter-block edge probability. For $x\in B_k$ and any function $f(y)$, we have
\begin{equation}
	\int_0^1\!W^{\mathrm{SBM}}(x,y)\,f(y)\,dy \;=\; \sum_{\ell = 1}^{n} p_{k\ell}\!\int_{B_\ell}\!\!f(y)\,dy\,,
\end{equation}
and the block degree
\begin{equation}
	d_k \;:=\; \int_0^1\!W^{\mathrm{SBM}}(x,y)\,dy \;=\; \frac{1}{n}\sum_{\ell = 1}^{n} p_{k\ell}\,,\quad x\in B_k
\end{equation}
is constant on each block. That is, the $n$-block SBM graphon is \emph{blockwise degree-homogeneous}.

Consider an initial condition that is independent of the graphon {position} $x$ within each block, so that $\rho(u,x,0) = \hat\rho_k(u,0)$ for $x\in B_k$. By the same argument as with degree-homogeneous graphons (see Section~\ref{sec:degree_homog}), the dynamics preserves $x$-independence within each block, so
\begin{equation}
	\rho(u,x,t) \;=\; \hat\rho_k(u,t)\quad\text{for }x\in B_k\,,\;t \geq 0\,,
\end{equation}
where $\hat\rho_k(u,t)$ is the opinion density of nodes in block $k$. Substituting $\rho(u,x,t) = \hat\rho_k(u,t)$ into the MF DW equation~\eqref{eq:MF_graphon} and using the block structure of $W^{\mathrm{SBM}}$ yields a closed coupled system of $n$ integro-differential equations:
\begin{widetext}
\begin{equation}
\begin{aligned}
	\frac{\partial \hat\rho_k(u,t)}{\partial t} &= \frac{n}{\sum_{j,\ell = 1}^{n} p_{j\ell}}\biggl[\frac{1}{\mu}\!\int_{|u - v| < \varepsilon\mu}\!\hat\rho_k(v,t)\!\sum_{\ell = 1}^{n}p_{k\ell}\,\hat\rho_\ell\!\left(v + \tfrac{u - v}{\mu},t\right)\,dv\\
		&\qquad\qquad\qquad\quad - \!\int_{|u - v| < \varepsilon}\!\hat\rho_k(u,t)\!\sum_{\ell = 1}^{n}p_{k\ell}\,\hat\rho_\ell(v,t)\,dv\biggr]\,,\quad k \in \{1,\ldots,n\}\,.
\end{aligned}
\label{eq:Pk_hat_closed_general}
\end{equation}
\end{widetext}
The marginal density 
is $\tilde\rho(u,t) = \tfrac{1}{n}\sum_{k = 1}^{n}\hat\rho_k(u,t)$.The system~\eqref{eq:Pk_hat_closed_general} coincides with the ``class-partitioned" MF DW equations that were derived in~\cite{fennell2021generalized} from a 
configuration model and nodes assigned to distinct degree classes. By using graphons, we obtain these class-{partitioned} MF DW equations as a special
 case of the graphon MF equation~\eqref{eq:MF_graphon} for a step graphon. A similar finite-dimensional description was derived previously by Coppini~\cite{coppini2021note} for a graphon Fokker--Planck equation, which 
 (like Eq.~\eqref{eq:MF_graphon}) is an infinite-dimensional nonlinear differential equation for a density that coupled via a graphon. However, this graphon 
 Fokker--Planck equation has a different interaction kernel, which is smooth and diffusive. 
For a {step graphon} with block-constant initial conditions, Coppini provedrigorously that the infinite-dimensional system is described exactly by a finite system 
of $n$ coupled equations. Equation~\eqref{eq:Pk_hat_closed_general} is the analogue of Coppini's result for the MF DW dynamics.

We now study the two-block SBM graphon with equal-sized blocks (see Figure~\ref{fig:graphons}). It is given by
\begin{align}
	W^{\mathrm{SBM}}(x,y) \;&=\; \sum_{k,\ell = 1}^{2} p_{k\ell}\,\mathbf{1}_{B_k}(x)\,\mathbf{1}_{B_\ell}(y)\,,
\label{eq:SBM_W}\\
	B_1 &= [0,\tfrac12]\,,\quad B_2 = (\tfrac12,1]\,,\quad p_{21} = p_{12}\,,\nonumber
\end{align}
with probability parameters $p_{11} = 0.08$, $p_{22} = 0.02$, and $p_{12} = 0.001$. 
The MF DW equations~\eqref{eq:Pk_hat_closed_general} for this graphon are
\begin{widetext}
\begin{equation}
\begin{aligned}
	\frac{\partial \hat\rho_k(u,t)}{\partial t} &= \frac{2}{p_{11} + p_{22} + 2p_{12}}\biggl[\frac{1}{\mu}\!\int_{|u - v| < \varepsilon\mu}\!\hat\rho_k(v,t)\!\sum_{\ell = 1}^{2}p_{k\ell}\,\hat\rho_\ell\!\left(v + \tfrac{u - v}{\mu},t\right)\,dv\\
		&\qquad\qquad\qquad\qquad\qquad - \!\int_{|u - v| < \varepsilon}\!\hat\rho_k(u,t)\!\sum_{\ell = 1}^{2}p_{k\ell}\,\hat\rho_\ell(v,t)\,dv\biggr]\,,\qquad k \in \{1,2\}\,.
\end{aligned}
\label{eq:Pk_hat_closed}
\end{equation}
\end{widetext}

\begin{figure*}[tbp]
    \centering
    \includegraphics[width=\linewidth]{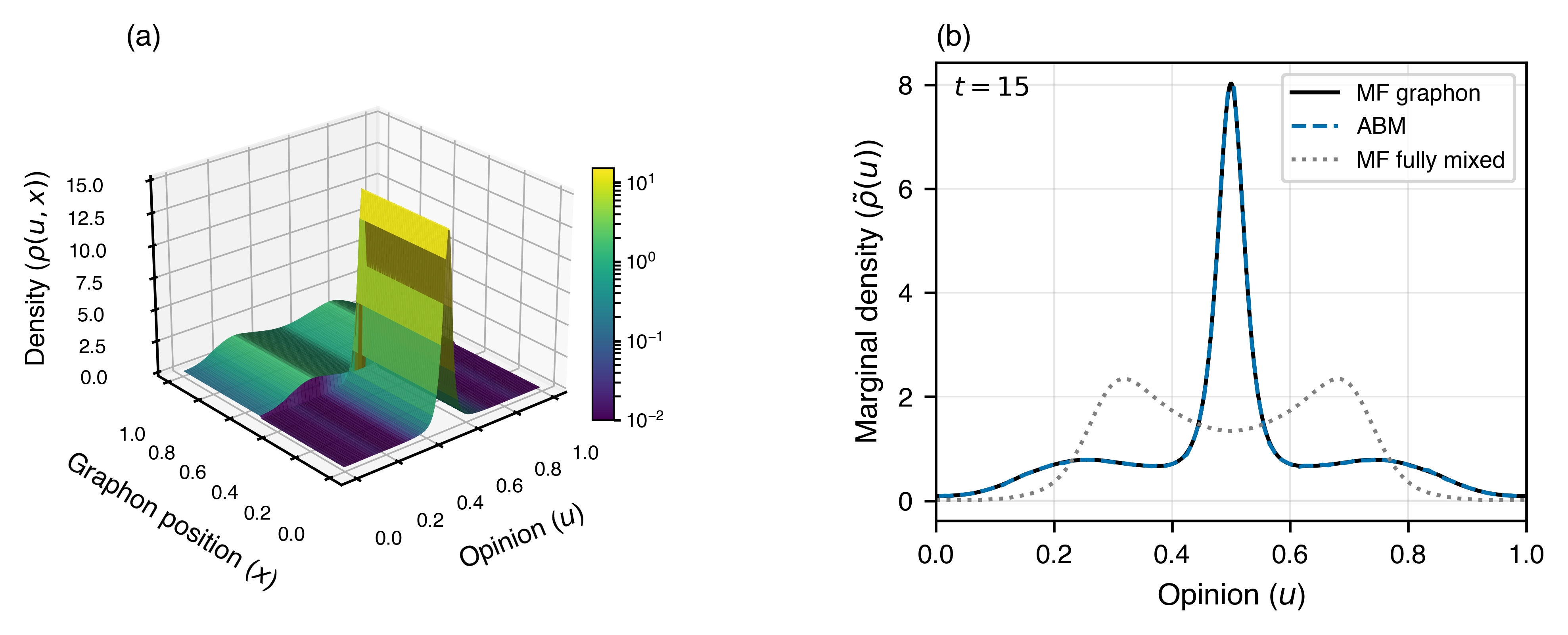}
    \caption{Mean-field DW {dynamics} at time $t = 15$ {on} a two-block stochastic-block-model (SBM)
    graphon with equal-sized blocks, connection probabilities $p_{11} = 0.08$,
    $p_{22} = 0.02$, and $p_{12} = 0.001$, and confidence bound $\varepsilon = 0.3$.
    In (a), we show the density {$\rho(u,x)$} as a surface over the
    graphon position $x$ and the opinion $u${. We color the surface by the value of $\rho$ on a base-$10$ logarithmic scale.}
    In (b), we show the marginal density $\tilde{\rho}(u)$. {The solid curve is the MF solution on the SBM graphon,
    the dashed curve is the mean of $10$ ABM simulations of DW dynamics on a single SBM graph with $N = 10^5$ nodes and
    the same connection probabilities as the graphon, and the dotted curve is the 
    solution of the DW MF equation~\eqref{eq:MF_fully_mixed} for a fully-mixed population.
    Each simulation starts from independent, uniformly distributed initial opinions, and
    different simulations have different random sequences of pairwise interactions.
    The graphon MF solution follows the ABM mean closely, but the fully-mixed MF solution does not.}}
    \label{fig:SBM_consensus}
\end{figure*}

We show a typical solution of Eq.~\eqref{eq:Pk_hat_closed} in Figure~\ref{fig:SBM_consensus} and demonstrate that the block structure of the SBM 
results in qualitatively different DW dynamics than those for a fully-mixed population.
In Figure~\ref{fig:SBM_consensus}(a), we show the density $\rho(u,x)$ as a three-dimensional surface plot at time $t = 15$. We partition the set of nodes into two blocks (i.e., ``communities"). 
Nodes with positions $x \in (0,0.5)$ belong to one block, and nodes with position $x \in [0.5,1)$ belong to a different block. The former block is denser than the latter block.
The two blocks evolve on different time scales, with the denser
block converging faster than the sparser
block. At time $t = 15$, the opinions in the denser block have already converged to a tall narrow peak, whereas the opinions 
in the sparser block are still spread 
across the entire opinion space $u$.

One can see the relative difference in the time scales of the two blocks
directly from the coupled system~\eqref{eq:Pk_hat_closed}. The sum on its right-hand side decomposes into an intra-block contribution (which is weighted by $p_{kk}$) and an inter-block contribution (which is weighted by $p_{12}$). 
When $p_{12} \ll \min\{p_{11},p_{22}\}$, one can ignore the inter-block term in the leading-order approximation, so the rate at which block $k$ evolves is determine by the intra-block prefactor 
$2\,p_{kk}/(p_{11} + p_{22} + 2p_{12})$. Therefore, the ratio of the intrinsic time scales of the two blocks is $p_{11}/p_{22}$. Therefore, in our example SBM graphon 
(with connection probabilities $p_{11} = 0.08$, $p_{22} = 0.02$, and $p_{12} = 0.001$), 
the sparser block evolves approximately $4$ times slower than the denser block, as we can see by comparing the solution for $\hat{\rho}_2(u,t = 20)$ to that for $\hat{\rho}_1(u,t = 5)$. Therefore, this leading-order approximation is reasonable
at least at early times. Accordingly, we expect the height of the central peak that $\hat{\rho}_{2}$ attains at time $t \approx 60$ to resemble the height of the central peak that $\hat{\rho}_{1}$ attains at time $t = 15$.
In Figure~\ref{fig:SBM_consensus}(b), we show the marginal density profile $\tilde{\rho}(u)$, which is the density of nodes with opinion $u$ in the entire graph, at time $t = 15$. The marginal density does not incorporate
information about the dynamics of nodes with different degrees, but one can
compare it directly both to ABM simulations on graphs
and to the solution of the original MF equation~\eqref{eq:MF_fully_mixed} for a fully-mixed population.

{In Figure~\ref{fig:SBM_consensus}(b)}, we also plot the density of the nodes with opinion $u$ from the ABM simulations of the DW model on an SBM graph 
with $N = 10^5$ nodes and the same connection probabilities ($p_{11} = 0.08$, $p_{22} = 0.02$, and $p_{12} = 0.001$) as in our two-block SBM graphon.
The plotted density is a mean across $10$ individual simulations on a single SBM graph. For each simulation, we draw the initial opinions independently from the uniform distribution on $[0,1]$.
In this figure, we also plot the solution of the MF equation~\eqref{eq:MF_fully_mixed} for a fully-mixed population.
 We see that the graphon MF equation~\eqref{eq:MF_graphon}
 captures the details of the density profile from the ABM simulations, whereas the MF equation for the fully-mixed population does not.
The graphon MF solution and the simulation results converge faster to the central peak than the convergence rate from the 
MF equation for a fully-mixed population. 
By the same time-rescaling argument that we used above to compare $\hat{\rho}_{2}$ to $\hat{\rho}_{1}$, we 
estimate that it takes a time $t \approx 23$ for the fully-mixed MF solution to reach the height that the central peak of the SBM graphon solution attains at time $t = 15$.
The MF density on the SBM graphon also correctly predicts the residual opinion mass in the tails, whereas the fully-mixed-population MF solution predicts that no mass remains
near the boundaries at time $t = 15$.

We now briefly summarize the ways in which the block structure of SBMs affects the DW dynamics.
First, the blocks speed up the dynamics and promote faster convergence of the opinion density to the main delta-function peaks than for the 
MF equation~\eqref{eq:MF_fully_mixed} for fully-mixed populations. Second, it results in higher densities than for a fully-mixed population near the boundary of the opinion space. 
This feature arises predominantly from small-degree nodes in the sparser
block, as these nodes evolve on a longer time scale than nodes in the denser block.

We also summarize our findings about the DW dynamics on finite-size graphs. We showed that the ABM
dynamics depends on network size and converges to a graphon MF solution as $N \to \infty$.
The graphon MF equation~\eqref{eq:MF_graphon} very closely matches the ABM DW dynamics.
However, the graphon MF peaks overshoot the delta-function peaks of the ABM dynamics.
This discrepancy arises from finite-size effects (see Section \ref{effects}) in the ABM simulations, which converge to graphon MF solutions as the network size $N \rightarrow \infty$.


\subsection{Finite-Size and Averaging-Artifact Effects}
\label{effects}
\begin{figure*}[tbp]
    \centering
    \includegraphics[width=\linewidth]{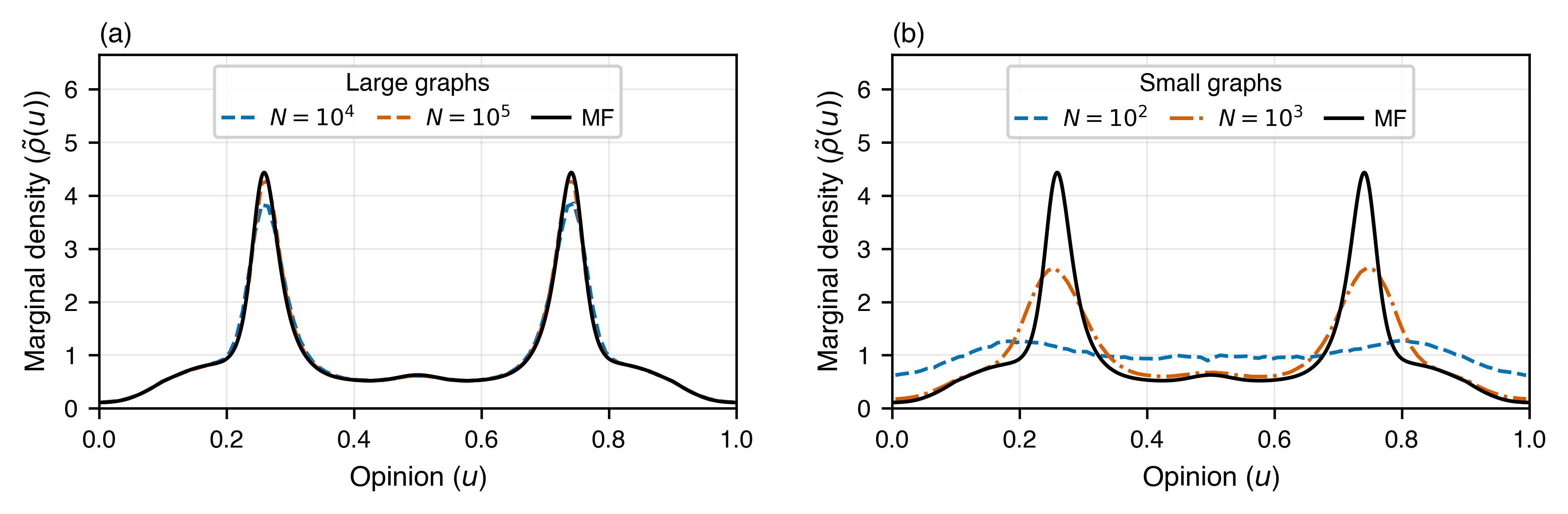}
    \caption{ABM simulations on SBM graphs converge
    to a graphon MF solution as we increase the graph size. 
    To illustrate this, we show the marginal opinion density $\tilde{\rho}(u)$ at time $t = 20$ for DW dynamics with confidence bound $\varepsilon = 0.2$ on an
    SBM with connection probabilities $p_{11} = 0.08$, $p_{22} = 0.02$, and
    $p_{12} = 0.001$. The solid black curves are graphon MF solutions on an SBM graphon, and the dashed
    and dash-dotted curves are means of ABM simulations. In (a), we show results for
    graphs with $N = 10^{4}$ nodes averaged over 1000 simulations and for graphs with $N = 10^{5}$ nodes averaged over
    100 simulations. These simulated densities reproduce the graphon MF profiles throughout opinion space,
    and the heights of their peaks approach the heights of the graphon MF peaks as we increase $N$.
    In (b), we show results for graphs with $N = 10^{2}$ and $N = 10^{3}$ nodes that we
    average over $10^{4}$ simulations. Their mean densities are markedly
    broader than the densities in the graphon MF solutions. This discrepancy is an artifact of naive ensemble averaging.}
    \label{fig:SBM_convergence}
\end{figure*}

In Figure~\ref{fig:SBM_convergence}, we examine the convergence of ABM simulations to the graphon MF solution as we increase the graph size. 
In Figure~\ref{fig:SBM_convergence}(a), we compare the ensemble-averaged densities of simulations on SBM graphs with $N = 10^4$ and $N = 10^5$ nodes, the same connection probabilities 
($p_{11} = 0.08$, $p_{22} = 0.02$, and $p_{12} = 0.001$) as each other, and the same confidence bound $\varepsilon = 0.2$.
For this confidence bound, the graphon MF solution converges to two peaks that are symmetric with respect to
the center of the domain. To mitigate the stochastic effects from randomly-distributed initial conditions, we obtain the simulation solutions by calculating 
means of many ABM simulations ($10^4$ simulations for $N = 10^2$ and $N = 10^3$ nodes, $1000$ simulations for $N = 10^4$ nodes, and $100$ simulations for $N = 10^5$ nodes) that each start from the same equally-spaced initial opinions~\footnote{We use multiple graphs for networks with sizes $N \leq 10^4$. However, due to computational costs, we use only one graph with $N = 10^5$ nodes.}.
 That is, the $N$ agents have opinions
 $u_i = (i - 1)/(N - 1)$, with $i \in \{1,\ldots,N\}$. The opinion values themselves are deterministic, and randomness in such an initial condition arises only due to which specific agents hold which specific opinions.
Equally-spaced initial opinions remove the sampling noise of independent uniform draws. This noise matters for small graphs, so we employ this type of initial condition both for the present convergence study and 
for the small Facebook network in Section~\ref{egonet}.
Aside from the heights of the two peaks, the mean ABM densities and the graphon MF solution match each other throughout
opinion space. The peaks become taller as one increases the graph size, and they eventually approach the height of the MF solution.
The peak-height discrepancy arises from the finite graph sizes in the simulations.
A finite number of agents occupy each region of opinion space, so a simulated opinion distribution cannot collapse as sharply as the MF opinion profile.

Our comparison of MF solutions with ABM simulations reveals another discrepancy, which one should not conflate with the 
finite-size effects that we illustrated in Figure~\ref{fig:SBM_convergence}(a) and just discussed above. This second discrepancy 
is an artifact of reporting the mean opinion density across many simulations, so it is not a property of any individual simulation.

In Figure~\ref{fig:SBM_convergence}(b), we compare the mean opinion densities on 
SBM graphs with $N = 10^2$ and $N = 10^3$ nodes. For these small graphs, the central peaks of the ABM curves differ noticeably in both shape and magnitude between each other 
and also from the graphon MF solutions. This discrepancy arises from an
averaging artifact. The DW equation~\eqref{eq:MF_graphon} converges to sharp, delta-function-like peaks. Stochasticity on small networks mostly preserves the shape and height of opinion peaks, but it shifts their positions 
away from the asymptotically predicted locations, and averaging over many such displaced peaks yields an opinion profile that is artificially broader than the opinion profile of any single simulation.
This issue is far more general than DW dynamics; it affects any dynamical process that converges to narrow peaks in which the stochasticity from finite-size effects shifts the positions of 
peaks. For example, suppose that a dynamical process converges to a narrow peak (e.g., from a Gaussian) that is centered in the middle of a domain. Placing several copies of this peak within a small neighborhood of an MF
position and averaging over them yields a markedly broader profile that poorly represents any individual simulation's distribution. This broadening is a property of the mean as an observable. Its size depends on how much the peak positions vary across simulations. 

As one can see in Figure~\ref{fig:SBM_convergence}(a), for graphs with $N = 10^4$ nodes, the mean ABM profile now
recovers the correct shape, so one can safely use graphs of this size or larger 
to benchmark the theoretical predictions of MF approaches. On smaller graphs, one has to be particularly careful when interpreting the results of simulation means.
When a graph is too small for an ensemble mean to be representative of the actual dynamics, it is better to report the results of individual simulations, or at least distributions of peak positions and heights across simulations, 
rather than only mean densities.


\subsection{Power-law graphons}\label{sec:PL}

In this section, we investigate the opinion density profiles of DW dynamics on graphs with power-law degree distributions. 
We create these graphs using the power-law graphon
\begin{equation}
    W^{\mathrm{PL}}(x,y) = \min\!\bigl\{1,\,C(xy)^{-\alpha}\bigr\}\,,
    \label{eq:PL_graphon}
\end{equation}
where $C > 0$ sets the edge density and $\alpha \in (0,1)$ controls the heaviness of the degree-distribution. We showed this graphon in Figure~\ref{fig:graphons}(c). This power-law graphon has been used 
in theoretical studies of networks with power-law degree distributions{~\cite{bollobas2007phase,borgs2019,medvedev2020kuramoto}}. A key advantage of it
is that it is an integrable function, so one can calculate many of its properties in closed form. Its degree function is
\begin{equation}
	d_{W^{\mathrm{PL}}}(x) = \begin{cases}
		1\,, & x \leq C^{1/\alpha} \\[4pt]
		\dfrac{C\,x^{-\alpha}}{1 - \alpha} - \dfrac{\alpha}{1 - \alpha}\dfrac{C^{1/\alpha}}{x}\,, & x > C^{1/\alpha}\,,
	\end{cases}
\label{eq:PL_degree_function}
\end{equation}
{and its edge density is}
\begin{equation}
	\gamma = C^{1/\alpha} + \frac{C - C^{1/\alpha}}{(1 - \alpha)^{2}} + \frac{\alpha\,C^{1/\alpha}}{1 - \alpha}\ln\!\left(C^{1/\alpha}\right)\,.
\label{eq:PL_edge_density}
\end{equation}
In the present paper, we refer to $W^{\mathrm{PL}}$ as the \emph{power-law graphon}, and we use the term ``power-law graph" for any graph that we obtain by sampling from it (following the procedure in Section~\ref{sec:W_theory}).

For our ABM simulations of DW dynamics, we use both dense and sparse power-law graphs.  
In Figure~\ref{fig:PL_degree_CCDF}, we showed the normalized degree distributions of these graphs. They are almost indistinguishable, aside from nodes with very small normalized degrees.
The sparsification factor for sampling the sparse graph is $\eta_N = 0.02$. In Table~\ref{tab:PL_graph_stats},we summarize the details of these power-law graphs.

\begin{table}[h]
    \centering
    \caption{Statistics of dense and sparse power-law graphs with $N = 5 \times 10^4$ nodes that we create using the power-law graphon~\eqref{eq:PL_graphon} with $C = 0.001$ and $\alpha = 0.9$.
     The sparsification factor for sampling the sparse graph is $\eta_N = 0.02$, 
      which scales every edge probability and hence scales the edge count.       
      We also give the percentage of nodes in the largest connected component (LCC) of each graph.} \smallskip
    \label{tab:PL_graph_stats}
    \begin{tabular}{lc|c}
        \hline
                     Property                  & Dense graphs\, & \,Sparse graphs \\
        \hline
        Number of nodes ($N$)            & $5\times10^4$      & $5\times10^4$      \\
        Sparsification factor ($\eta_N$) & $1$                & $0.02$             \\
        Edge density ($\gamma$)          & $2.2\times10^{-2}$ & $4.5\times10^{-4}$ \\
        Mean degree ($\langle d\rangle$) & $1.1\times10^{3}$  & $22$               \\
        Number of edges ($M$)            & $2.7\times10^{7}$  & $5.6\times10^{5}$  \\
        {Nodes in the LCC} 		& $100$\% & $99.97$\% \\
        \hline
    \end{tabular}
\end{table}

\begin{figure*}[tbp]
    \centering
    \includegraphics[width=\linewidth]{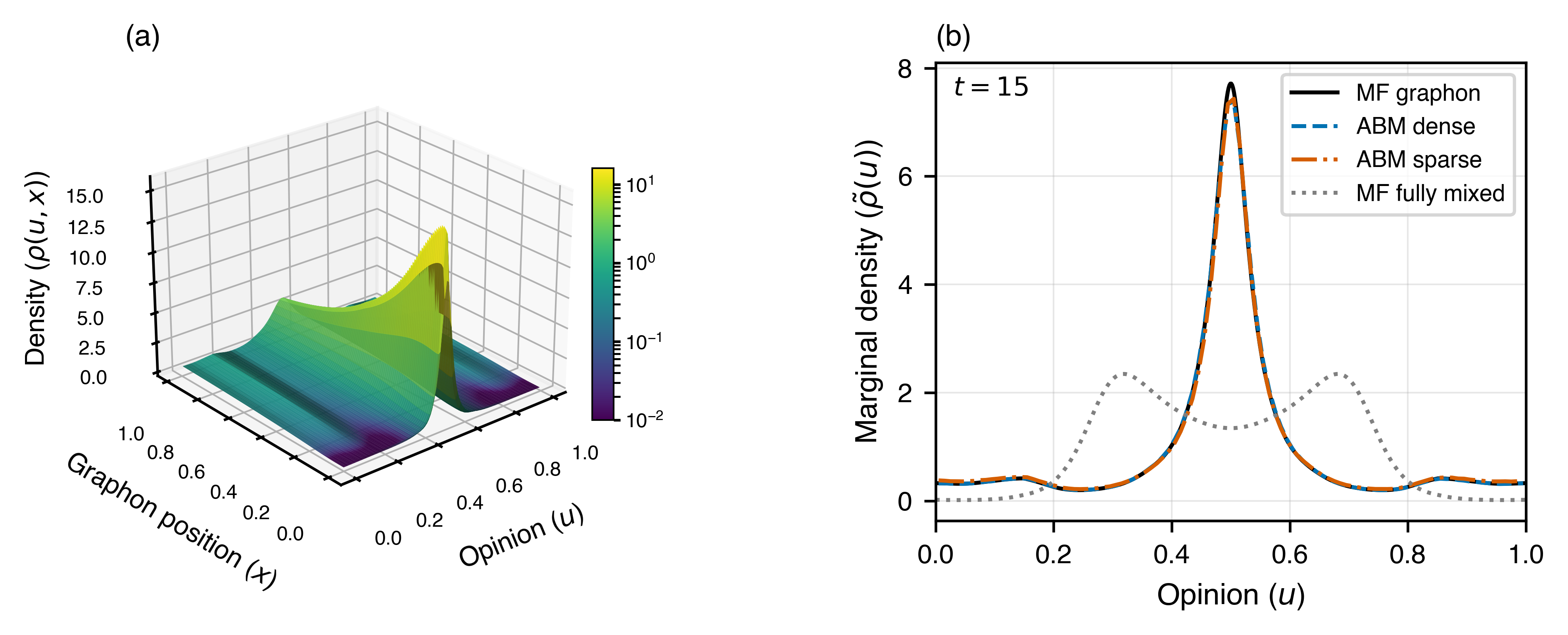}
    \caption{Mean-field DW dynamics at time $t = 15$ on the power-law graphon~\eqref{eq:PL_graphon} {with}
    $C = 0.001$, exponent $\alpha = 0.9$, and confidence bound $\varepsilon = 0.3$.
    In (a), we show the density $\rho(u,x)$ as a surface over the graphon position $x$ and the opinion $u$.
    We color the surface by the value of $\rho$ on a base-$10$ logarithmic scale.
    In (b), we show the marginal density $\tilde{\rho}(u)$. {The solid curve is the MF solution on the power-law
    graphon, the dashed and dash-dotted curves are the means of $100$ ABM simulations of DW dynamics on a dense
    power-law graph and on a sparse power-law graph (with sparsification factor $\eta_N = 0.02$), respectively, 
    with $N = 5\times10^{4}$ nodes, and the dotted curve is the solution of the DW MF equation~\eqref{eq:MF_fully_mixed} for a fully-mixed population.
    We sample the dense graph and the sparse graph independently from the same graphon.
    Each simulation starts from independent, uniformly distributed initial opinions, and different simulations have
    different random sequences of pairwise interactions.
    The ABM means on the dense and sparse graphs are almost indistinguishable, and the graphon MF solution successfully approximates
    both of them. The fully-mixed MF solution develops two side peaks instead of a central peak.}}
    \label{fig:PL_consensus}
\end{figure*}

In Figure~\ref{fig:PL_consensus}, we show a typical solution and compare it to ABM simulations of DW dynamics on dense and sparse graphs that we sample from the power-law graphon~\eqref{eq:PL_graphon}. 
Similar to the DW dynamics on the SBM graphon (see Section \ref{sbm-sims}), the DW dynamics on a power-law graphon converges faster than for a fully-mixed population, and the converged opinion profiles also have different shapes, especially near the boundaries. 
As with the SBM graphon,
the density of nodes with extreme opinions is higher than for a fully-mixed population.
Additionally, the opinion densities of the DW dynamics on dense and sparse graphs are indistinguishable and they are
well-captured by the graphon MF equation~\eqref{eq:MF_graphon}. Even though the dense and sparse graphs have different mean degrees, their normalized degree distributions are almost indistinguishable aside from small-degree nodes, and it is the normalized degree distribution (which is characterized by the graphon degree function) that determines the DW dynamics. 
The graphon MF equation 
thus gives an excellent approximation of the solution for the whole class of graphs whose normalized degree distribution is characterized by this
graphon degree function. This result gives immediate practical benefits, as it allows one to gain insights into the qualitative behavior of DW dynamics on large dense graphs of this type. 
Dense graphs  are expensive to generate and to store, and one can safely replace simulations on dense graphs by simulations on much sparser graphs with extremely similar normalized degree distributions 
to save both memory and graph-generation time.
{These savings are helpful for both individual ABM simulations and for calculating mean results across many ABM simulations. For sufficiently large graphs, 
one can successfully reproduce both opinion densities of individual simulations on dense graphs and mean opinion densities across many simulations by calculating the
 corresponding quantities on sparse graphs that one samples from the same graphon. The corresponding sparse and dense graphs should have the same number of nodes, and almost all nodes of a sampled sparse graph should be in a single connected component when the corresponding dense node is connected.
  In our example, the dense power-law graph is connected, and the largest connected component (LCC) of the sparse power-law graph has $99.97$\% of its nodes (see Table~\ref{tab:PL_graph_stats}).
The space to store a graph's edge list in memory scales linearly with the number of edges, so the memory savings are approximately
$1/\eta_N$ (i.e., the inverse of the sparsification factor). For the graphs in Table~\ref{tab:PL_graph_stats},
$1/\eta_N = 50$, and the stored graphs differ in size by a factor of $49$. For very large graphs, the memory savings are significant. A dense graph with $10^{8}$ edges already requires several gigabytes to hold in memory.

\begin{figure*}[tbp]
    \centering
    \includegraphics[width=\linewidth]{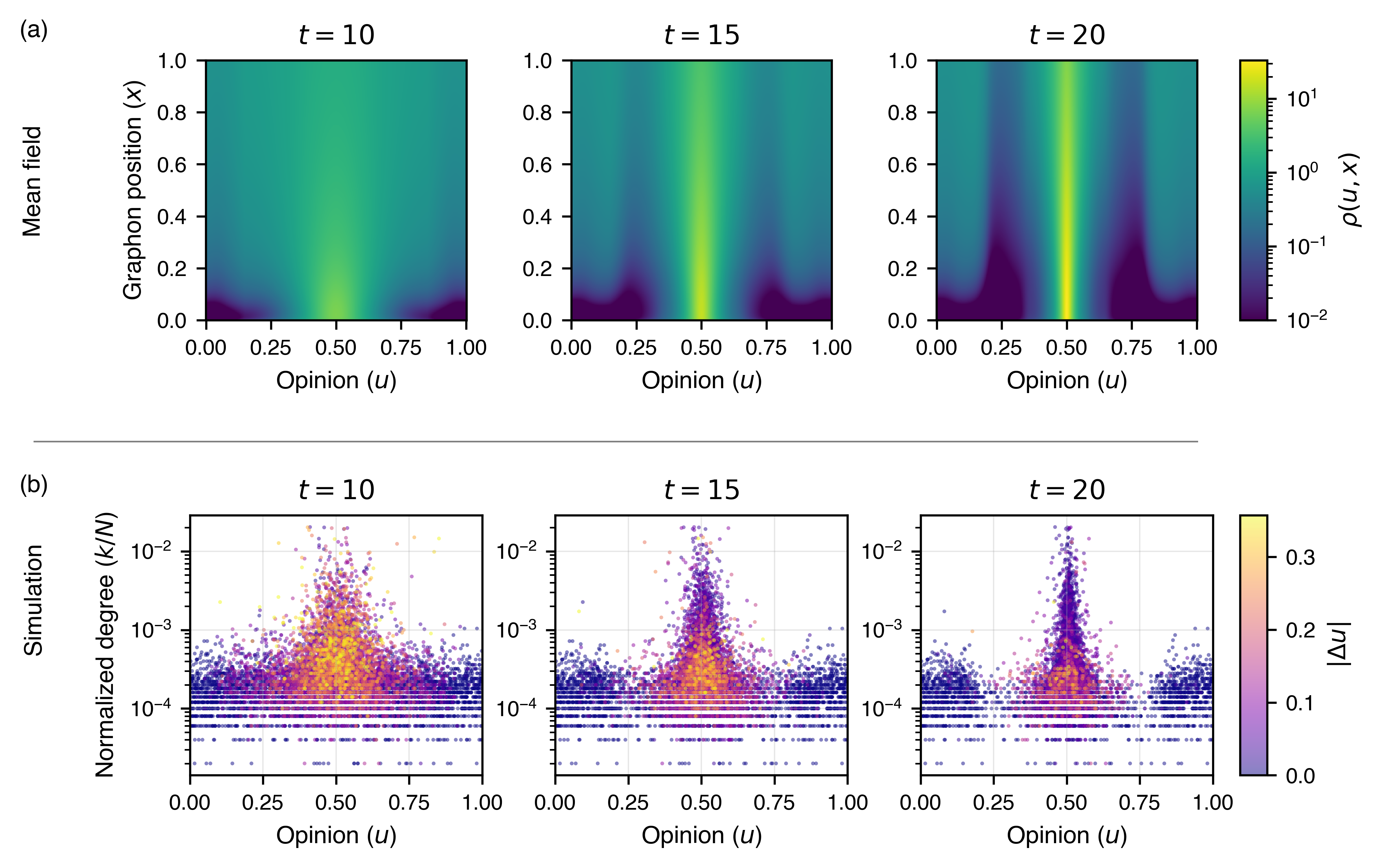}
    \caption{DW dynamics at times $t = 10$, $t = 15$, and $t = 20$ on the power-law graphon~\eqref{eq:PL_graphon} and on a graph that we sample from it. 
    The confidence bound is $\varepsilon = 0.3$, and the graphon parameters are $C = 0.001$ and $\alpha = 0.9$. In (a), we show the graphon MF opinion density 
    $\rho(u,x)$ as a heat map over the opinion $u$ and the graphon position $x$.
     We color the heat map by the value of $\rho$ on a base-$10$ logarithmic scale.
    In (b), we show scatter plots of normalized degree $k/N$ versus opinion for an ABM DW simulation on a sparse power-law graph with $N = 5\times10^{4}$ nodes and a uniformly random distribution of initial opinions.
    We use base-$10$ logarithmic axes for the normalized degree.
    The panels in (b) use the same random sample of $10^{4}$ nodes, with each node colored by the magnitude $|\Delta u|$ of its opinion change {over the preceding $5$ time units.}}
    \label{fig:PL_consensus_combined}
\end{figure*}

We illustrate another important conclusion in Figure~\ref{fig:PL_consensus_combined}, where we plot the evolution of the density $\rho(u,x,t)$ over time as a heat map. In Figure~\ref{fig:PL_consensus_combined}(a), we show the 
graphon MF opinion density $\rho(u,x)$ at times $t = 10$, $t = 15$, and~$t = 20$. At time $t = 10$, the opinion density begins to concentrate around $u = 0.5$, with the large-degree nodes 
(which have small~$x$) converging first. By time $t = 20$, there is a clear central peak.

In Figure~\ref{fig:PL_consensus_combined}(a), we also observe the formation of two symmetric mass concentrations near the boundaries of opinion space. We purposely refer to them as 
\emph{mass concentrations} and avoid calling them ``opinion clusters" for reasons that will become clear below. 
We emphasize two observations about these mass concentrations. First, they form at the $x$ positions that correspond to small-degree nodes. Second, the magnitudes of these mass concentrations do not increase notably with time. However, their boundaries become clearer as the main peak draws mass from nearby regions of opinion space.
These observations suggest that these mass concentrations consist of nodes that are not changing their opinions in practice due to 
the DW dynamics. These nodes will not update their opinions, as their neighbors have moved away from them in opinion space and are separated from them by {at least} the confidence bound.

In Figure~\ref{fig:PL_consensus_combined}(b), we illustrate the above observations using {ABM} simulations of DW dynamics on a large sparse graph that we create from the $W^{\mathrm{PL}}$ graphon.
We show the results of these simulations as scatter plots of {the normalized degrees $k/N$ of individual nodes versus their opinions}. We color the nodes by the magnitudes $|\Delta u|$ of their opinion change in the preceding time interval of length $\Delta t = 5$, and we highlight where the dynamics are still active. At time $t = 10$, large opinion shifts are widespread, indicating that opinion-cluster formation is underway for all degree classes. By time $t = 15$, the large-degree nodes have converged tightly around $u \approx 0.5$ and have negligible subsequent changes in opinions, whereas small-degree nodes continue to appreciably adjust their opinions. We emphasize that the nodes in the symmetric mass concentrations near the boundaries barely move in opinion space after time $t = 10$. Therefore, they are excluded from the DW dynamics in practice, as all of their neighbors have moved {at least the confidence bound away} from them in opinion space. If we draw an analogy with synchronization phenomena, one can think of these nodes as akin to an unsynchronized mass in a chimera state~\cite{panaggio2015chimera}.

To verify that the aforementioned nodes are indeed frozen with respect to the DW dynamics, we construct an ``effective graph" (as has been insightful in previous studies of BCMs~\cite{li2023activity,li2025adaptive}), which we show in Figure~\ref{fig:aux_graph_PL}. An edge in an effective graph exists when its attached nodes can interact with each other via the DW dynamics. In other words, (1)~these nodes are adjacent in the graph (which represents a social network) on which we run the DW dynamics and (2)~their current opinions differ from each other by less than the confidence bound.
An effective graph thus evolves with time. In Figure~\ref{fig:aux_graph_PL}, we show a scatter plot of {the normalized degrees of nodes versus their opinions}, and we color these nodes according to whether they belong to the largest connected component (LCC) of the effective graph at time $t = 20$. In this figure, we show the LCC (in gray) in the center of the opinion space and many isolated nodes (in orange) with small degrees and opinions near the boundaries of the opinion space. In Table~\ref{tab:eff_graph_components}, we summarize statistics about the structure of this effective graph. About 11\% of the nodes are disconnected from the LCC, and about 9\% of the nodes in the graph are isolated nodes. The largest component that is not in the LCC has 6 nodes.

\begin{figure}[tbp]
    \centering
    \includegraphics[width=\linewidth]{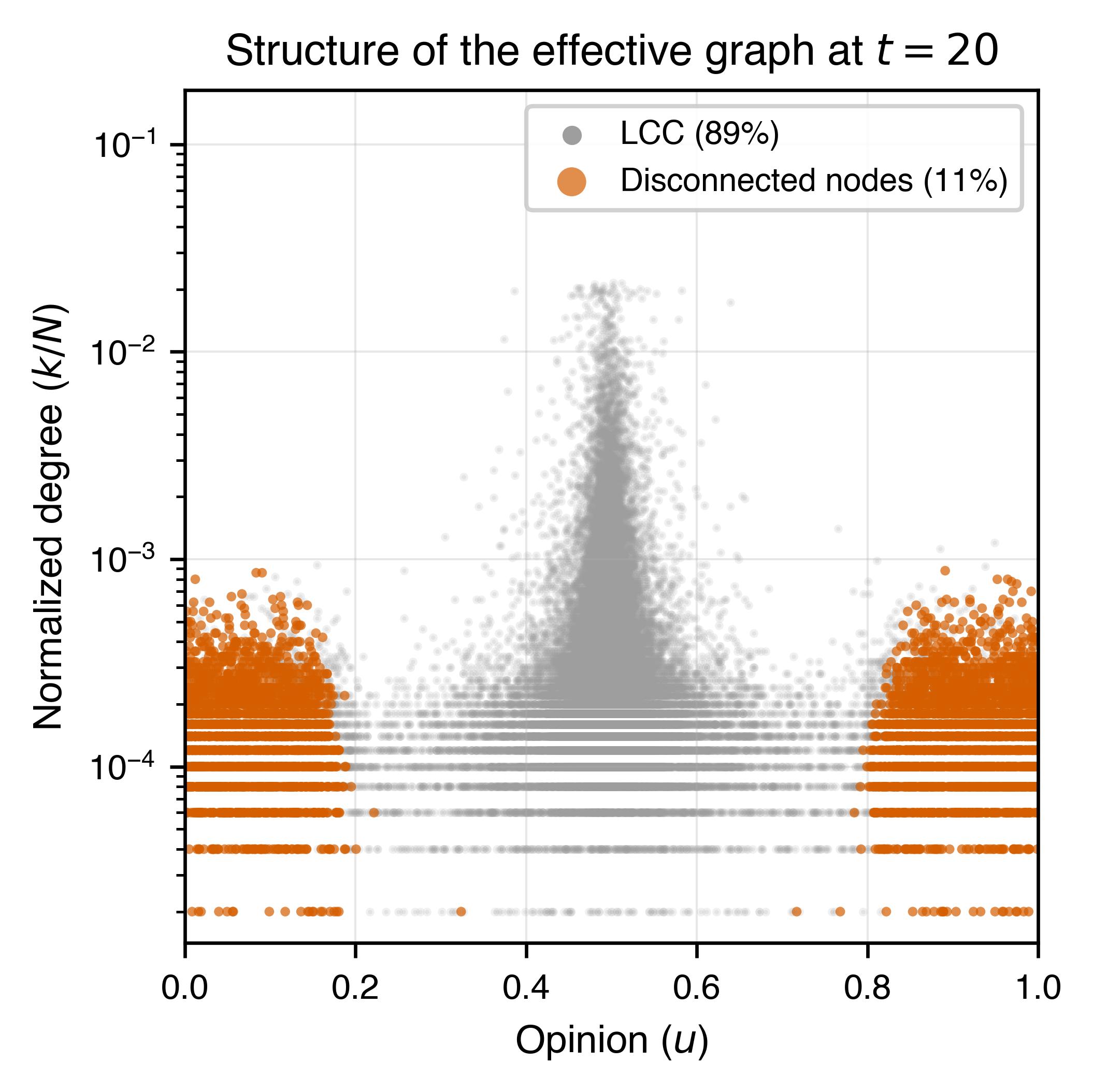}
    \caption{Normalized degree $k/N$ versus opinion for nodes in the effective
    graph of an ABM DW simulation with confidence bound $\varepsilon = 0.3$ on a power-law graph (with $N = 5 \times 10^4$ nodes, 
    $C = 0.001$, and $\alpha = 0.9$) at time $t = 20$. This simulation has a uniformly random distribution of initial opinions.
        The gray dots show the nodes in the effective graph's largest connected component (LCC), and the orange dots show the nodes (which constitute 11\% of the $N$ nodes) that are
    disconnected from the LCC. The disconnected nodes have small
    normalized degrees and occur near the boundaries of opinion space.}
    \label{fig:aux_graph_PL}
\end{figure}

\begin{table*}[t]
    \centering
    \caption{Several properties of the effective graph in Figure \ref{fig:aux_graph_PL} for ABM DW dynamics with confidence bound 
    $\varepsilon = 0.3$ on a power-law graph (with $N = 5 \times 10^4$ nodes, $C = 0.001$, and $\alpha = 0.9$) at time $t = 20$.}
    \label{tab:eff_graph_components}
    \begin{tabular}{l|c}
        \hline
        LCC size (\% of $N$)     & \,$44511$ nodes (i.e., $89.0$\% of the nodes) \\
        Non-LCC nodes             & $5489$ nodes (i.e., $11.0$\% of the nodes) \\
        Isolated nodes            & $4556$ nodes (i.e., $9.1$\% of the nodes)\\
        Largest non-LCC component & $6$ nodes      \\
        Median degree of isolated nodes \, & $7$  \\
        Median degree in LCC      & $12$      \\
        \hline
    \end{tabular}
\end{table*}

This observation raises the question of whether or not it is justified to refer to every set of agents with similar opinions as an ``opinion cluster" in the DW model. 
If not, then what are the essential characteristics of an opinion cluster? Our analysis suggests that meaningful opinion clusters should form a connected component of an effective graph (as was also suggested in~\cite{li2023activity,li2025adaptive}), and it also suggests that one should demand that an opinion cluster have at least two nodes, so that the opinions of its nodes can still evolve due to DW dynamics.
Moreover, because the opinion-averaging mechanism on a continuous opinion space never reaches a steady state, the opinion clusters keep evolving indefinitely (although their opinions may change very little as a result of such evolution). 
Isolated nodes in an effective graph do not change their opinions any more, much like oscillators in an
unsynchronized mass in a chimera state in a model of coupled oscillators.

In a previous study~\cite{dubovskaya2023analysis}, Dubovskaya~\etal used linear stability analysis of the MF DW equation on configuration-model graphs~\cite{fennell2021generalized} to estimate the number and positions of opinion clusters as a function of the confidence bound. They identified large opinion clusters but missed small ones that arise in numerical solutions. Dubovskaya~\etal attributed this situation to such small opinion clusters having masses that are at least an order-of-magnitude smaller than the mass of large opinion clusters. Our finding suggests an alternative interpretation: such small ``opinion clusters'' may not be genuine opinion clusters in a dynamical sense; it may be better to instead interpret them as accumulations of dynamically ``frozen'' small-degree nodes.


\subsection{A real-world network: A Facebook egocentric network}\label{egonet}

In this subsection, we simulate the graphon MF DW equation~\eqref{eq:MF_graphon} on a real-world social network. To do this, we first estimate a graphon function from an individual finite-size network~\cite{gao2021minimax,borgs2017graphons}, and we then numerically solve~\eqref{eq:MF_graphon} on this graphon.

Estimating a graphon from a graph is a computationally demanding task, so it is realistically doable only
for relatively small graphs. Most prior uses of such methods have considered graphs with 
 a few hundred to at most a few thousand nodes~\cite{chatterjee2015matrix,zhang2017neighbourhood,sischka2022em}. 
 Moreover, only recently have low-rank approaches been used to estimate graphons from observed graphs with thousands of nodes, and one scalability study considered 
 graphs with as many as $1.1\times10^{4}$ nodes}~\cite{fan2025lowrank}. 
 Graphon theory is built for very large networks, so there is a notable gap between what it requires and what is computationally feasible in practice. 
 However, researchers have successfuly employed graphons that have been constructed from real-world networks 
 to approximate dynamics on moderate-size graphs, such as a Twitter conversation network with a few thousand nodes~\cite{during2026media}.

\begin{figure*}[tbp]
    \centering
    \includegraphics[width=\linewidth]{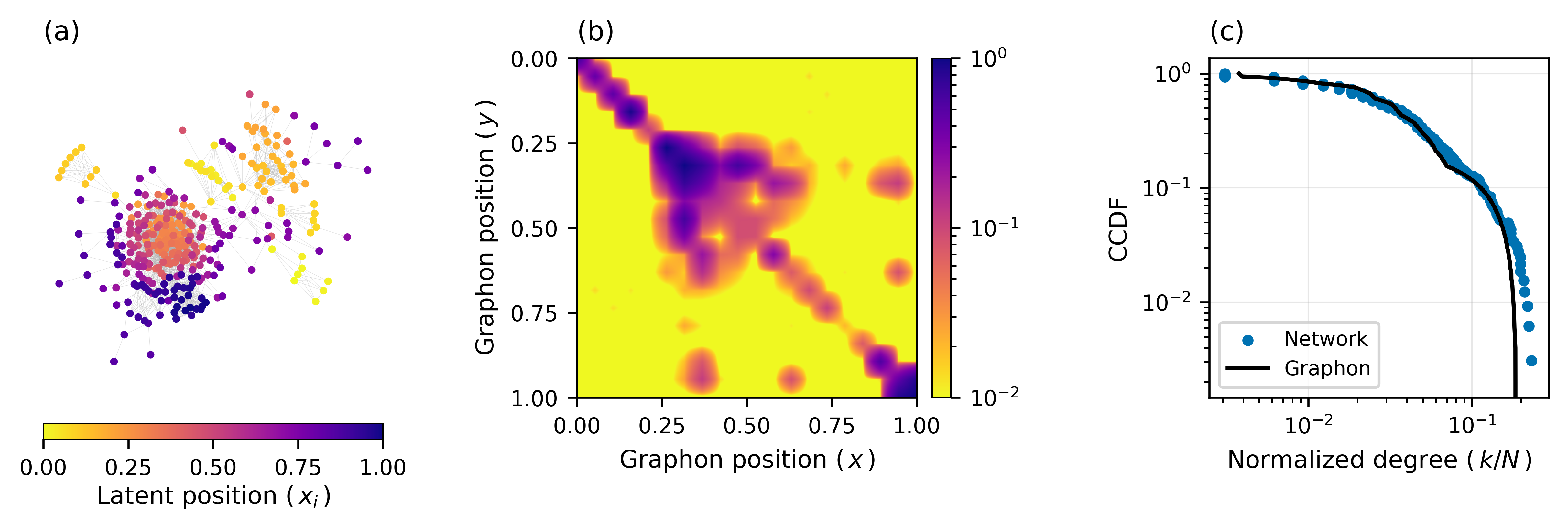}
    \caption{A Facebook egocentric network (with $N = 324$ nodes and $2514$ edges) along with a graphon
    that we estimate from it. In (a), we show the network with the nodes colored according to their estimated 
    positions $x_i$. In (b), we show the associated smooth graphon estimate on a logarithmic color scale
    from $10^{-2}$ to $10^{0}$, with all values of $10^{-2}$ or less in the same color. 
    In (c), we compare the normalized CCDF of the degree distribution of the network (dots) with that of the graphon
    degree function $d_W(x) = \int_0^1 W(x,y)\,dy$ (solid curve) on base-$10$ logarithmic axes.}
    \label{fig:facebook_graph_graphon}
\end{figure*}

For our real-world example, we use the LCC (which has $N = 324$ nodes) of a Facebook egocentric network (i.e., ``ego network") from the Stanford Network-Analysis Platform (SNAP) data sets~\cite{leskovec2014snap}.
To construct an ego network, one starts with a node (i.e., an ego) and includes all of its neighboring nodes and all of the edges between those neighboring nodes~\cite{crossley2015}. An ego network thus encodes the local neighborhood structure around a single node (i.e., an ego and its ``alters''), rather than the structure of a network as a whole~\cite{perry2018egocentric,borgatti2018analyzing}.
This Facebook ego network is an undirected network with a heterogeneous degree distribution, with degrees ranging from $1$ to $77$ and a mean degree of $15.5$. 
In Figure~\ref{fig:facebook_graph_graphon}(a), we show this network, which has a few communities that are linked to each other through large-degree hub nodes.

To construct a graphon for the Facebook ego network, we use the \textsc{GraphonPy} package~\cite{sischka2022em}. Estimating a graphon requires placing each node at a graphon position
in $[0,1]$ and fitting a smooth connection-probability surface $W(x,y)$ over these positions. To do this, \textsc{GraphonPy} uses an expectation--maximization (EM) scheme that combines Markov chain Monte-Carlo (MCMC) 
sampling of these {positions} using penalized B-spline smoothing of $W(x,y)$~\cite{sischka2022em}. 
In Figure~\ref{fig:facebook_graph_graphon}(b), we show our estimated graphon.
To verify the quality of the estimate, we compare the graphon degree function $d_W(x) = \int_0^1 W(x,y)\,dy$ with the normalized degrees $k/N$ of the network using CCDFs (see Figure~\ref{fig:facebook_graph_graphon}(c))
The graphon degree function closely tracks the empirical degree distribution until it deviates in the large-degree tail, where finite-size effects are most pronounced.

\begin{figure*}[tbp]
    \centering
    \includegraphics[width=\linewidth]{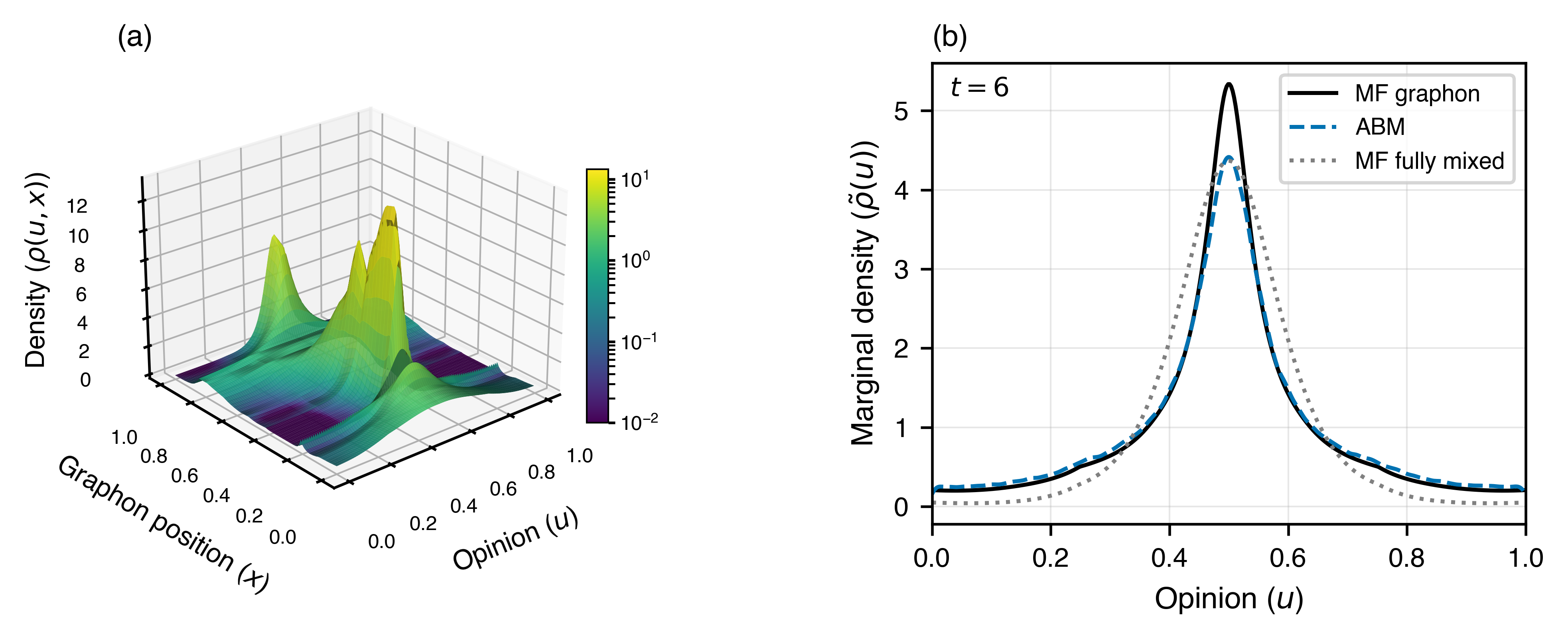}
    \caption{The solution at time $t = 6$ of the MF DW equation~\eqref{eq:MF_graphon} with confidence bound $\varepsilon = 0.5$ on the graphon that we estimate from the Facebook ego network. In (a), we show the 
    joint density {$\rho(u,x)$} as a surface over the graphon position $x$ and the opinion $u$. In (b), we show the marginal density $\tilde{\rho}(u)$. The solid black curve is the MF solution of Eq.~\eqref{eq:MF_graphon} on the 
    ego-network graphon, the dashed blue curve is the mean of $1000$ ABM simulations on the Facebook ego network
    with equally-spaced initial opinions, and the dotted gray curve is the MF solution of Eq.~\eqref{eq:MF_fully_mixed} for a fully-mixed population. 
    The graphon MF solution follows the ABM mean in the tails and includes
    its notches near opinions $u = 0.25$ and $u = 0.75$, which the fully-mixed MF solution misses.}
    \label{fig:facebook_consensus}
\end{figure*}

We evaluate our estimated graphon on the grid of graphon positions that we use in our numerical computations
(see Section~\ref{sec:degree_homog}). We then solve the system numerically. In Figure~\ref{fig:facebook_consensus}, we show the solution of Eq.~\eqref{eq:MF_graphon}
on the Facebook ego-network graphon. In Figure~\ref{fig:facebook_consensus}(a), we show the solution as a 3D surface plot, which reveals the variation of the opinion distribution across 
the graphon positions~$x$. The central consensus peak near $u = 0.5$ occurs for
all graphon positions~$x$, but the peak's height varies substantially with $x$. Nodes with large degrees converge faster than nodes with small degrees, which retain broad opinion distributions for longer times. 
In Figure~\ref{fig:facebook_consensus}(b), we compare the mean of
ABM simulations of DW dynamics to the marginal density $\tilde{\rho}(u)$ of 
graphon MF and fully-mixed MF
solutions. To minimize the stochasticity due to using the small network, we use equally-spaced initial conditions for these {ABM} simulations.
The graphon MF solution matches the ABM solutions very well in both peak height and tail shape. 
In fact, this agreement seems surprisingly good, as we are estimating dynamics
on a small graph (which we expect to be prone to finite-size effects) 
 using a method that assumes infinitely-large networks. The mean curve from our ABM simulations has notches near the opinions $u = 0.25$ and $u = 0.75$, which the graphon MF equation~\eqref{eq:MF_graphon} 
 captures but the fully-mixed MF equation~\eqref{eq:MF_fully_mixed} does not.


\section{Conclusions and discussion}\label{sec:conclusion}

In studies of opinion dynamics on networks, it is common to employ mean-field (MF) descriptions to obtain simpler and ideally analytically tractable approximations, so that one does not rely solely
on agent-based-model (ABM) simulations. Such MF descriptions traditionally assume a fully-connected population, where all individuals can interact with each other. Extensions of these MF descriptions 
to incorporate network structure usually make very stricture assumptions about that structure.
 Consequently, is desirable to develop more general MF descriptions of opinion dynamics.

{In the present paper, we formulated an MF theory for the Deffuant--Weisbuch (DW) opinion model, which is a canonical bounded-confidence model (BCM), on any large network with a graphon limit.
We derived a graphon MF DW equation in the form of a single integro-differential equation~\eqref{eq:MF_graphon} for the density $\rho(u,x,t)$ of nodes with opinion $u$ at 
 graphon position $x$, and we used this MF equation to
 study the behavior of nodes at particular graphon positions and significantly refine
 the usual MF description (which is based on fully-mixed 
 populations~\cite{Ben-Naim2003}) of DW dynamics. This single MF equation replaces an
entire family of network problems that previously was
accessible only to numerical simulations.
We then studied DW dynamics on a variety of graphons and their associated finite-size graphs, and we thereby showed that graphon MF DW solutions are qualitatively similar to DW dynamics both on synthetic graphs 
with known closed-form graphons
and on a real-world Facebook egocentric graph with an associated graphon that we estimated from data.}

The insights that we obtained using our graphon MF description illustrates that graphons provide a powerful approach to study opinion dynamics on networks and reveals 
properties of the dynamics that are not visible from numerical simulations on individual graphs. In the next several subsections, we summarize our key results.


\subsection{Insights about Deffuant--Weisbuch dynamics from our mean-field graphon description}

We start by summarizing general conclusions about DW dynamics on graphons and their associated graphs.
In the next several paragraphs, we discuss these results.

First, we demonstrated that the DW dynamics on any degree-homogeneous graphon---which are characterized by constant degree functions---matches 
the dynamics on a fully-mixed population for any initial opinion distribution that does not depend on graphon position.
Erd\H{o}s--R\'enyi (ER), $k$-nearest-neighbor ($k$-NN), and (much less intuitively) Watts--Strogatz (WS) graphons are all degree-homogeneous, so the DW dynamics is very similar on their associated graphs. The rewiring probability (which creates shortcut edges) in WS graphs plays no role in DW dynamics on graphs as they become infinitely large.

Second, we established that the graphon degree function governs the DW
  dynamics on graphons. The DW dynamics on large dense graphs and sparse
  graphs that one samples from the same graphon are governed
  by the same graphon MF equation, so the DW model evolves very similarly on such graphs (and
  evolves identically as the graphs become infinitely large), as we verified for
  power-law graphons.
 Therefore, the graphon MF equation describes an equivalence class of graphs with the same normalized (by graph size) degree function. Consequently, one can safely replace ABM simulations on dense graphs
 by ABM simulations on sparser graphs of the same size that one constructs using the same graphon (assuming that most of their nodes are in a single connected component if the original dense graph is connected).
 Such sparse graphs require far less memory than their corresponding dense graphs, and it is also much faster to generate them.
 
Third, we examined two degree-heterogeneous graphon families---stochastic-block-model (SBM) graphons and power-law graphons---and we illustrated that DW dynamics on them (1) converge faster than on fully-mixed populations 
and (2) have higher node densities near the boundaries of opinion space than for fully-mixed populations. 


\subsection{A refined notion of ``opinion cluster"}

Our analysis of our graphon MF DW equation~\eqref{eq:MF_graphon} also suggests a sharpened notion of ``opinion cluster".
Specifically, it illustrates sets of nodes that one should \emph{not} treat as opinion clusters.

The concentrations of nodes with opinions near the boundaries of opinion space, which are visible as peaks in opinion density (e.g., for the SBM graphs and power-law graphs)
 are \emph{not} opinion clusters in a dynamical sense. Using time-dependent effective graphs,in which two nodes are adjacent to each other if and only if the difference between their current opinions is 
 {less than} the confidence bound and they also adajcent in the original graph, we showed that these peaks consist of small-degree nodes with opinions that differ from their neighbors' opinions by 
 {at least} the confidence bound, thereby ``freezing" the opinions of these nodes and preventing further opinion updates. (This situation resembles the unsynchronized components of chimera states in models of coupled oscillators on networks.) Therefore, we propose to identify dynamical opinion clusters with connected components of an effective graph that have at least two nodes.
From this perspective, genuine opinion clusters in a continuous opinion space never actually
stop evolving (although the changes in opinions eventually become very small).


\subsection{Finite-size effects and ensemble-averaging artifacts}

Our comparison of graphon DW dynamics with with ABM simulations of DW dynamics also yields two other interesting observations.
 
 The first observation is that ABM DW dynamics depends on graph size and converges to 
 graphon MF dynamics as graphs become infinitely large (i.e., as their number of nodes becomes infinite).

The second observation is methodological and applies beyond DW dynamics to dynamical processes on graphs more generally.
We observed that DW dynamics converges to sharp, delta-function opinion peaks as graphs become infinitely large. On small graphs, stochasticity largely preserves 
the shape and height of opinion peaks but shifts their positions away from their asymptotically predicted locations.
Consequently, the mean opinion density across ABM simulations
is broader and shallower than the opinion density in individual simulations that contribute to it. 
That is, the mean opinion density differs from the opinion density of a represent member of the ensemble of simulations.
This phenomon is not a finite-size effect; it reflects a property of the ensemble mean as an observable rather than a property of dynamics on a finite-size graph. Any ABM with sharply peaked states and peaks that differ across individual simulations is subject to this phenomenon. Therefore, it is important to accompany ensemble means of such ABMs with trajectories from individual simulations (or at least by distributions of peak positions and heights).


\subsection{Future directions}

There are many valuable ways to extend our work. We discuss some of them in the next few paragraphs.

One promising direction is to conduct a bifurcation analysis of the the DW model's graphon MF equation~\eqref{eq:MF_graphon} for a variety of different graphons, which can arise 
either from models or from estimates from real-world data. A bifurcation analysis will allow one to analyze how network topology affects the number and positions of opinion clusters 
for different values of the confidence bound. Dubovskaya \etal~\cite{dubovskaya2023analysis} carried out a bifurcation analysis for the DW model on configuration-model graphs 
with two degree classes, and they observed both a primary opinion cluster and potentially additional small opinion clusters.
However, as our analysis suggests, these small ``clusters" may not be opinion clusters in a dynamical sense. Using our graphon MF DW equation, one can extend such bifurcation analysis to numerous synthetic and real-world graphs
 exploiting both recent tools from kinetic theory and McKean--Vlasov approaches on random graphs~\cite{loy2025essentials,bertoli2025phase},
 recent results about the spectra of ultrametric graphons~\cite{moran2026ultrametric}, insights into
  inverse spectral problems for graphons~\cite{backhausz2026graphons}{, and a recent bifurcation analysis of a saturating-interaction opinion model on graphons~\cite{xing2026graphons}.}
  We expect that converting a graphon DW equation into a spectrally tractable form will require deriving a limiting
Fokker--Planck operator~\cite{carrillo2008overpopulated}, which one can then analyze
around a steady state using kinetic techniques.

Another valuable open direction is analyzing the combined impact of network topology and graphon-position-dependent initial conditions. In the present paper, we considered only initial conditions that are independent of 
graphon positions. For such initial conditions, we demonstrated that the DW dynamics on graphs that one constructs from degree-homogeneous graphons are all extramely similar (and become indentical as a graph becomes infinitely large)
to DW dynamics on fully-mixed populations, even though such finite-size graphs can have very different structures.
This property need not hold for initial conditions that depend on graphon positions, and it is important to build on our investigation to consider such situations.

Another valuable extension of our work is to study the joint evolution of graphons and opinion dynamics and thereby examine graphon limits of coevolving networks~\cite{berner2023adaptive}. 
Nagel~\etal~\cite{nagel2026} recently used graphons to derive reduced models of homophily-driven network rewiring. In their model,
the collective variable that best describes the dynamics is the fraction of edges whose attached nodes have attributes that differ by less than a threshold. 
(These edges thereby resemble the edges of our effective graphs.)
Recent investigations of adaptive Cucker--Smale flocking dynamics~\cite{kuehn2026adaptive} and, more generally, of evolution equations on coevolving networks~\cite{carrillo2026coevolving} 
suggest a viable analytical route for such studies.
{Recent investigations of graph limits of opinion dynamics also offer further tools. Bonnet~\etal~\cite{bonnet2022consensus} proved consensus for first-order graphon dynamics with time-dependent topologies 
by adapting the classical ``scrambling coefficient" to graphons, and Ayi and Pouradier Duteil~\cite{ayi2021meanfield} (see also the review~\cite{ayi2024large}) derived mean-field and large-graph 
limits for a Hegselmann--Krause opinion model with influence weights that evolve with time.
The frameworks of Bonnet~\etal~\cite{bonnet2022consensus} and Ayi and Pouradier Duteil~\cite{ayi2021meanfield} both assume Lipschitz-continuous interaction kernels. 
It is worthwhile to extend these frameworks to the discontinuous bounded-confidence kernel of the DW model.

Our results are also relevant to the control of opinion dynamics through
network interventions. Miller and Su~\cite{miller2026} showed numerically that a
suitably chosen time-dependent graphon can steer a Hegselmann--Krause
bounded-confidence model to consensus instead of fragmentation. Our results
suggest that one should do a similar analysis of DW dynamics by controlling the graphon degree function, 
especially with initial opinions that do not depend on graphon position.

More generally, we expect that using graphon descriptions will lead to numerous insightful results in the study of many dynamical processes on networks.
We expect that graphon theory will become an increasingly important tool in the study of network dynamics.


\begin{acknowledgements}

AD was funded jointly by Taighde \'Eireann -- Research Ireland (under Grant numbers 13/RC/2094\_2 and 16/IA/4470) and by the 
European Research Council (ERC) via the ID-COMPRESSION project (under Grant number 101124175), which is funded in part by the European Union. 
AD also acknowledges a Charlemont Grant from the Royal Irish Academy.
The expressed views and opinions are our own views only and do not necessarily reflect the views
of the European Union or the European Research Council Executive Agency. Neither the European Union nor the granting authority can be held responsible for them. 
We thank Jos\'e Carrillo and James Gleeson for helpful comments, and we especially thank Edith Zhang for her extensive and valuable comments on an early version of our manuscript.

We used versions 4.6--5 of the AI tool Claude Opus (by Anthropic) to help prepare the present paper. At an early stage of manuscript preparation, 
we used Claude to proofread and edit the language of author-written text to improve grammar and
readability. We wrote the initial versions of all code that produced data, and we subsequently used Claude to optimize it for speed and memory usage. We also used Claude to assist in 
writing the code that produces the figures. We reviewed, verified, and extensively modified all 
text to ensure its accuracy, and we checked all AI-assisted code. All statements in the article represent our own views, and obviously we
 take full responsibility for all content of this article.

\end{acknowledgements}


\section*{Data availability}

The code to produce the results and figures of our paper, along with the data that it generates, are available at our repository~\cite{alina-repository}.




%


\end{document}